\documentclass[runningheads]{llncs}
\usepackage{amsmath,amssymb}
\usepackage{booktabs,array,xspace}
\usepackage{graphicx}
\usepackage{xcolor}
\usepackage{url}
\usepackage{float}
\usepackage[hidelinks]{hyperref}
\usepackage{orcidlink}
\floatstyle{ruled}
\newfloat{algorithm}{tbp}{loa}
\floatname{algorithm}{Algorithm}
\newcounter{algline}

\newcommand{\AL}{\refstepcounter{algline}\makebox[1.1em][r]{\scriptsize\thealgline}}
\newcommand{\llbracket}{[\![}
\newcommand{\rrbracket}{]\!]}
\makeatletter
\@ifundefined{assumption}{
  \spnewtheorem{assumption}{Assumption}{\bfseries}{\itshape}
}{}
\makeatother

\newcommand{\tool}{\textsf{zkCEGIS}\xspace}
\newcommand{\Sk}{S}
\newcommand{\Sab}{S^{\sharp}}
\newcommand{\Holes}{H}
\newcommand{\Ins}{X}
\newcommand{\Outs}{Y}
\newcommand{\pre}{\mathit{pre}}
\newcommand{\real}{\mathit{real}}
\newcommand{\Sol}{\mathit{Sol}}
\newcommand{\Fam}{\mathcal{F}}
\newcommand{\NONE}{\textsf{NONE}}
\newcommand{\UNREAL}{\textsf{UNREALIZABLE}}

\begin{document}

\title{Program Synthesis from Hidden Test Suites}
\titlerunning{Synthesis from Hidden Test Suites}
\author{Zunchen Huang  \orcidlink{0000-0002-5837-9960} }
\authorrunning{Z. Huang}
\institute{zunchenhuang@gmail.com}
\maketitle

\begin{abstract}
We propose a method for synthesizing programs from hidden test suites, such as the regression suite of a
vendor or the tests of a programming contest. Counterexample-guided inductive synthesis (CEGIS) is not
suitable for this setting, because every counterexample reveals a hidden test. In our method, the owner of
the suite answers each candidate program with a box of hole values, together with a zero-knowledge proof
that some hidden test refutes every candidate in the box. We prove that all checked answers are consistent
with one suite fixed in advance, and bound the information that they reveal about this suite. We have
evaluated our tool, named \tool, on both synthetic and real test suites. On sketches derived from
CodeContests, boxes that contain only the candidate solve 184 of 206 runs, and reveal at most 13.3 bits
about the hidden suite. Larger boxes reduce the median number of rounds from 51 to 10, at the cost of a
larger bound on the revealed information. In both cases, a round takes only milliseconds.
\keywords{Program synthesis \and CEGIS \and Zero-knowledge proofs \and Abstract interpretation \and
Quantitative information flow}
\end{abstract}

\section{Introduction}\label{sec:intro}

In program synthesis, the specification is often given as a test suite. However, the owner of a test
suite may not want to share it. For example, a vendor may check the patches submitted by its contractors
against a regression suite built from years of bug reports, and a programming contest may reuse tests that
the participants never see. The reason for hiding the tests is that, once a test is given away, it is
easy to write a program just to pass this test, and thus the test can no longer tell whether a program is
correct. As a result, the owner of the suite, which we call the \emph{grader}, is willing to say whether
a program passes the suite, but not why the program fails. The other party, which we call the
\emph{learner}, wants to synthesize a program that passes the suite, and often has private tests of its
own.

Unfortunately, existing synthesis techniques need exactly the information that the grader wants to hide.
Consider counterexample-guided inductive synthesis (CEGIS)~\cite{solar-lezama06,jha-seshia17} as an
example. In each round, the learner proposes a candidate program, an oracle returns an input on which
the candidate fails, and the learner adds this input to its constraints before proposing the next
candidate. When the oracle is a hidden test suite, each of these inputs comes from a hidden test. Thus,
the learner obtains one more hidden test in every round.

There are two ways to avoid giving the tests away, but both have limitations. First, the grader may
answer only ``pass'' or ``fail'', as autograders and contest judges do today. In this case, the learner
can only exclude the candidate that it has just tried. Furthermore, nobody can check whether the answers
of the grader are correct, or tell how much these answers reveal about the suite. Second, the grader may
run the synthesis procedure by itself. However, this requires the learner to hand over its own tests.

To fill the gap, we propose a method for synthesizing programs from hidden test suites, where every answer
of the grader comes with a proof. In our method, the program to be synthesized is given as a public
sketch, i.e., a program with holes, and a candidate is an assignment of values to these holes. The grader
answers each candidate with a \emph{box} $E$ of hole values around the candidate, together with a
zero-knowledge (ZK) proof that some hidden test refutes \emph{every} candidate in $E$. To construct the
proof, we run interval abstract interpretation of the sketch on the hidden test, while letting the
holes range over $E$. If the abstract output does not contain the expected output of the test, no
candidate in $E$ can pass the test. Therefore, the learner can remove the entire box from the search
space without seeing the test.

\begin{figure}[t]
\centering
\input{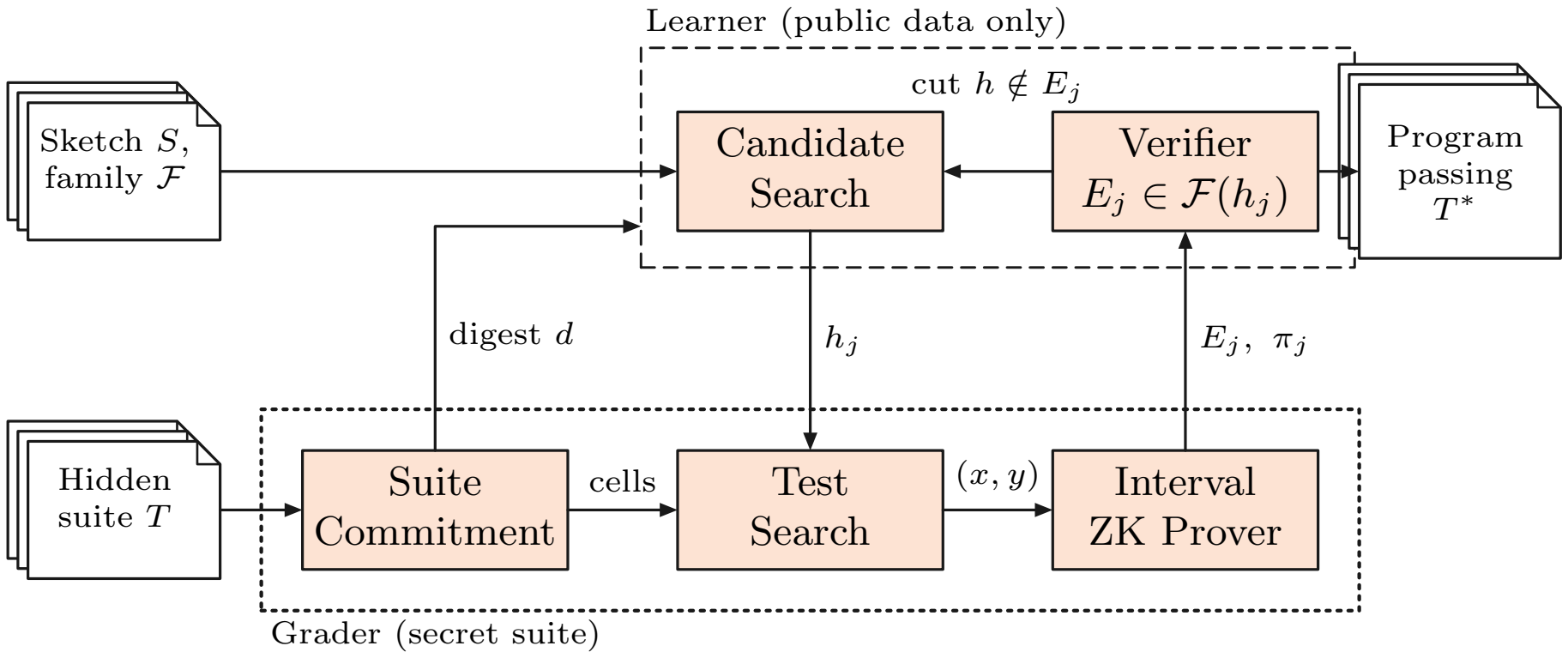}
\caption{Overview of our method. The learner sees only the public sketch, the digest $d$ of the committed
suite $T^{*}$, the boxes $E_j$ and the proofs $\pi_j$.}
\label{fig:overview}
\end{figure}

Fig.~\ref{fig:overview} shows an overview of our method. The input consists of the public sketch and the
hidden test suite, and the output is a program that passes the hidden test suite. Internally, our method
first requires the grader to commit to its suite. Toward this end, the grader sorts the tests and pads
them to a fixed number of cells, which hides the number of tests. It also proves that the committed cells
match a digest $d$, which has been published for all learners of the same cohort, and that they
contain at least $N_0$ distinct tests, where $N_0$ is public. Then, the learner and the grader interact in
rounds. In round $j$, the learner proposes a candidate $h_j$, and the grader returns a box $E_j$ from a
public family $\Fam(h_j)$ together with a ZK proof $\pi_j$. After checking both the box and the proof, the
learner excludes all candidates in $E_j$ from its search. Finally, when the candidate passes all of the
committed tests, the grader proves this fact in zero knowledge, and the learner returns the candidate.

Our method relies on two observations. First, the statement proved in each round is about the hole space,
which is public, whereas the hidden test is used only as a private witness. Thus, the learner can check by
itself whether the box is one of the boxes that the grader is allowed to use. Second, since the proofs are
zero knowledge, the learner learns nothing beyond the boxes and the final answer. As a result, the set of
boxes that the grader is allowed to use, which we call the \emph{statement family}, bounds what even an
adaptive learner can learn about the suite. In this paper, we consider three statement families. With
\emph{point statements}, the box contains only the candidate itself ($E=\{h\}$), which reveals the least
information but also removes the fewest candidates per round. With \emph{maximal boxes}, the grader may
use any box around the candidate, which removes the most candidates per round. With \emph{dyadic boxes},
each side of the box must be an aligned block of the domain of the hole, which is between the other two.

We have implemented our method in a tool named \tool, which uses VOLE-based ZK
proofs~\cite{quicksilver,ferret}. We have evaluated it on 16 synthetic sketches, the test suites of
IntroClass~\cite{introclass} and Codeflaws~\cite{codeflaws}, and 201 sketches derived from
SyGuS-Comp~\cite{sygus} and CodeContests~\cite{alphacode}. We compare \tool with classical CEGIS and with
synthesis on the grader's side in terms of the effectiveness, the leakage and the efficiency.

Our experimental results on the 62 sketches from CodeContests show that point statements, dyadic
boxes and maximal boxes solve 184 of 206, 217 of 310 and 264 of 310 runs, respectively, within a round
budget fixed in advance. With point statements, a session reveals at most 13.3 bits about the hidden
suite. This is comparable to synthesis on the grader's side, for which the bound is 6 to 40 bits on the
synthetic and real sketches. With boxes, the median number of rounds is reduced from 51 to 10, but the
bound becomes larger by hundreds of bits. In all of these cases, a round takes only milliseconds. We have
also evaluated a learner with 32 private tests, which it never sends to the grader. When the first
candidate of this learner fails the hidden tests, the final program is correct in 39 of 73 runs with point
statements, which is the same as when both suites are pooled on one side, and in 36 of 72 runs with
maximal boxes, compared with 40 when both suites are pooled.

While our method guarantees that the final program passes the hidden suite, it does not guarantee that
the program is correct. On the real suites of IntroClass and Codeflaws, for example, about half of the
programs certified by our method are wrong. This is not caused by our proofs, since the programs returned
by classical CEGIS and by synthesis on the grader's side have the same problem.

To summarize, we make the following contributions:
\begin{itemize}
\item We formulate the problem of synthesizing a program from a hidden test suite, and propose a protocol
  to solve the problem. In this protocol, every answer of the grader is a ZK proof that a hidden test
  refutes a box of hole values, where the refutation is checked by interval abstract interpretation
  inside the proof.
\item We prove that all checked cuts and the final answer are consistent with one suite, which is fixed by a
  public digest, and give a concrete soundness error. We also prove that a session of at most $Q$ rounds
  leaks at most $\log_2(2\sum_{t<Q}\Phi^t+\Phi^Q)$ bits about the suite, where $\Phi$ is the width of the
  statement family or the number of boxes that an honest grader may return for a candidate.
\item We evaluate \tool on 16 synthetic sketches, the real suites, and 201 sketches from SyGuS-Comp and
  CodeContests, and compare it with classical CEGIS and with synthesis on the grader's side.
\end{itemize}

The remainder of this paper is organized as follows. We illustrate our method with an example in
Sect.~\ref{sec:example}, and formulate the problem in Sect.~\ref{sec:problem}. Then, we present our
protocol in Sect.~\ref{sec:method}, its guarantees in Sect.~\ref{sec:guarantees}, and our implementation
in Sect.~\ref{sec:impl}. We present the experimental results in Sect.~\ref{sec:eval}. After reviewing
the related work in Sect.~\ref{sec:related}, we give our conclusions in Sect.~\ref{sec:conclusion}. The
full proofs are in App.~\ref{app:proofs}, and additional results are in App.~\ref{app:tables}.

\section{Motivating Example}\label{sec:example}

In this section, we use an example to illustrate how our method works. Consider a contractor who needs to
repair the bounds guard of an array access, and a vendor who accepts the repair only if it passes the
hidden regression tests of the vendor. The sketch of the repair is
\[
  \Sk[h_1,h_2](i,n)\;=\;\textsf{ite}\bigl(h_1\le i \,\wedge\, i<n+h_2,\ 1,\ 0\bigr),
\]
where the inputs are $i\in[-8,40]$ and $n\in[0,32]$, and the holes are $h_1,h_2\in[-4,4]$. Thus, there are
81 candidates in total. The intended program is $0\le i<n$, i.e., $(h_1,h_2)=(0,0)$, and the vendor has
128 hidden tests that are labelled by this program.

In our method, the contractor is the learner and the vendor is the grader. Assume that the contractor
sends the candidate $(h_1,h_2)=(-2,4)$. The vendor answers with a box $E$ around this candidate, together
with a ZK proof that some hidden test refutes every candidate in $E$. As an example, consider the box
where $h_1\in[-4,4]$ and $h_2\in[1,4]$, which is refuted by any hidden test with $i=n\ge 4$ and output
$0$. This is because, when the holes range over the box, interval evaluation shows that both $h_1\le i$
and $i<n+h_2$ are always true. Thus, every candidate in $E$ outputs $1$, which differs from the expected
output of the test. After checking the proof, the contractor removes all of the 36 candidates in the box.
However, the contractor learns neither which test refutes the box, nor the input or the output of this
test.

\begin{figure}[t]
\centering
\input{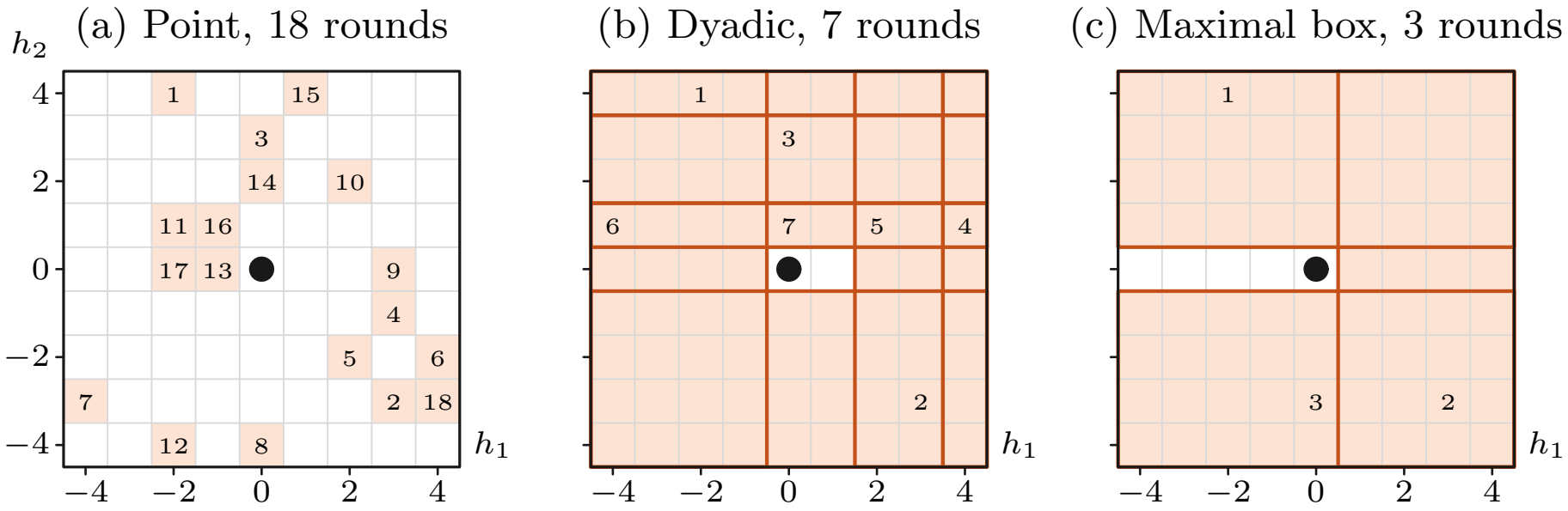}
\caption{One session on the guard sketch with 128 hidden tests and each statement family. Shaded
cells are candidates cut by the boxes (outlined). Numbers give the round $j$ at the candidate $h_j$.
The dot is the final candidate, which is the intended program $(0,0)$.}
\label{fig:guard}
\end{figure}

The statement family, which is fixed in advance, decides how large the box may be.
Fig.~\ref{fig:guard} shows one session with each of the three families on the same hidden suite. With point
statements (Fig.~\ref{fig:guard}a), every round removes only the candidate itself, and the contractor
needs 18 rounds. With dyadic boxes (Fig.~\ref{fig:guard}b), each side of a box is an aligned block of the
domain of the hole, e.g., $[-4,-1]$ or $[2,3]$, and the contractor needs 7 rounds. With maximal boxes
(Fig.~\ref{fig:guard}c), the vendor may answer with any box around the candidate, and the contractor needs
only 3 rounds. In all three cases, the session ends with a proof that the candidate $(0,0)$ passes all of
the 128 hidden tests.

While larger boxes reduce the number of rounds, they may also reveal more about the hidden tests. A point
statement says only that the candidate fails some test, whereas the shape of a maximal box depends on the
test that refutes it, and thus may carry information about this test. We will come back to this
difference in Sect.~\ref{sec:guarantees}.

\section{Problem Formulation}\label{sec:problem}

In this section, we first define program sketches and their interval semantics, and then formulate the
problem of synthesizing a program from a hidden test suite.

\subsection{Sketches}\label{sec:hs-setting}

We consider loop-free integer programs with holes. Their syntax is shown at the top of
Fig.~\ref{fig:semantics}, where $c\in\mathbb{Z}$ is a constant, $x_1,\dots,x_n$ are the inputs, and
$h_1,\dots,h_m$ are the holes.

\begin{definition}[Sketch]\label{def:sketch}
A \emph{sketch} is a tuple $\Sk=(e,\Ins,\Holes,\pre)$, where $e$ is an integer term over the inputs
$x=(x_1,\dots,x_n)$ and the holes $h=(h_1,\dots,h_m)$, $\Ins=\prod_{i}[a_i,b_i]$ and
$\Holes=\prod_{k}[d_k,u_k]$ are integer boxes, called the \emph{input domain} and the \emph{hole
space}, and $\pre$ is a Boolean term over the inputs, called the \emph{precondition}. A
\emph{candidate} is a point $h\in\Holes$, and $\Sk[h](x)\in\mathbb{Z}$ denotes the value of $e$ under
the standard semantics, with the inputs and holes bound to $x$ and $h$. The \emph{output domain}
$\Outs$ is a public interval that contains $\Sk[h](x)$ for all $x\in\Ins$ and $h\in\Holes$. We obtain it by
evaluating the interval semantics of Sect.~\ref{sec:semantics} on $e$ over $\Ins$ and $\Holes$.
\end{definition}

\begin{definition}[Test suite, solutions]\label{def:solutions}
A \emph{test} is a pair $(x,y)\in\Ins\times\Outs$, and a \emph{test suite} $T$ is a finite set of tests
with at most one output per input. A candidate $h$ \emph{passes} $T$ if $\pre(x)\Rightarrow\Sk[h](x)=y$ for
every $(x,y)\in T$, and the \emph{solutions} of $T$ are
\[
  \Sol_T=\{\,h\in\Holes \mid h \text{ passes } T\,\}.
\]
The sketch is \emph{unrealizable} for $T$ if $\Sol_T=\emptyset$.
\end{definition}

All guarantees of our method are about $\Sol_T$, where $T$ is the suite that the grader commits to. Whether
the candidates in $\Sol_T$ also satisfy the intended specification is a separate question, which we study
empirically in Sect.~\ref{sec:eval}.

\subsection{Interval Semantics}\label{sec:semantics}

\begin{figure}[t]
\centering\small
\[
\begin{array}{@{}r@{\;\;}c@{\;\;}l@{}}
e & ::= & c \;\mid\; x_i \;\mid\; h_k \;\mid\; e_1+e_2 \;\mid\; e_1-e_2 \;\mid\; -e
          \;\mid\; e_1\times e_2 \;\mid\; \textsf{ite}(b,e_1,e_2)\\[1pt]
b & ::= & \textsf{true} \;\mid\; e_1<e_2 \;\mid\; e_1\le e_2 \;\mid\; e_1=e_2
          \;\mid\; b_1\wedge b_2 \;\mid\; b_1\vee b_2 \;\mid\; \neg b
\end{array}
\]
\hrule height 0.4pt\vspace{2pt}
\[
\begin{array}{@{}l@{\;=\;}l@{\quad\;\;}l@{\;=\;}l@{}}
\llbracket c\rrbracket^{\sharp} & [c,c] &
\llbracket e_1<e_2\rrbracket^{\sharp} & (u_1<\ell_2,\ \ \ell_1\ge u_2)\\
\llbracket x_i\rrbracket^{\sharp} & [x_i,x_i] &
\llbracket e_1\le e_2\rrbracket^{\sharp} & (u_1\le\ell_2,\ \ \ell_1> u_2)\\
\llbracket h_k\rrbracket^{\sharp} & [d'_k,u'_k] &
\llbracket e_1=e_2\rrbracket^{\sharp} & (\ell_1=u_1=\ell_2=u_2,\ \ u_1<\ell_2\vee u_2<\ell_1)\\
\llbracket e_1+e_2\rrbracket^{\sharp} & [\ell_1+\ell_2,\ u_1+u_2] &
\llbracket b_1\wedge b_2\rrbracket^{\sharp} & (t_1\wedge t_2,\ \ f_1\vee f_2)\\
\llbracket e_1-e_2\rrbracket^{\sharp} & [\ell_1-u_2,\ u_1-\ell_2] &
\llbracket b_1\vee b_2\rrbracket^{\sharp} & (t_1\vee t_2,\ \ f_1\wedge f_2)\\
\llbracket e_1\times e_2\rrbracket^{\sharp} & [\min P,\ \max P] &
\llbracket \neg b\rrbracket^{\sharp} & (f,\ t)
\end{array}
\]
\vspace{4pt}
\[
\frac{\llbracket b\rrbracket^{\sharp}=(1,0)}
     {\llbracket e_0\rrbracket^{\sharp}=I_1}\;\textsc{(It-T)}
\qquad
\frac{\llbracket b\rrbracket^{\sharp}=(0,1)}
     {\llbracket e_0\rrbracket^{\sharp}=I_2}\;\textsc{(It-F)}
\qquad
\frac{\llbracket b\rrbracket^{\sharp}=(0,0)}
     {\llbracket e_0\rrbracket^{\sharp}=I_1\sqcup I_2}\;\textsc{(It-U)}
\]
\caption{Syntax of sketches (top) and their interval semantics on a concrete input $x$ over a box
$E=\prod_k[d'_k,u'_k]\subseteq\Holes$. We write $I_i=\llbracket e_i\rrbracket^{\sharp}=[\ell_i,u_i]$
and $\llbracket b_i\rrbracket^{\sharp}=(t_i,f_i)$; $P=\{\ell_1\ell_2,\ell_1u_2,u_1\ell_2,u_1u_2\}$;
$\sqcup$ is the interval hull; $e_0=\textsf{ite}(b,e_1,e_2)$; $\llbracket\textsf{true}\rrbracket^{\sharp}=(1,0)$ and
$\llbracket -e\rrbracket^{\sharp}=[-u,-\ell]$.}
\label{fig:semantics}
\end{figure}

At the center of our method is an abstract semantics, defined in Fig.~\ref{fig:semantics}, that evaluates a
sketch on one concrete input for an entire box of candidates at once. Given a fixed input $x$ and a nonempty
box $E\subseteq\Holes$, the semantics $\llbracket\cdot\rrbracket^{\sharp}=
\llbracket\cdot\rrbracket^{\sharp}_{x,E}$ maps an integer term to an interval, and maps a Boolean term to a
pair $(t,f)$ of bits. Here, $t$ means that the term is true for every $h\in E$, and $f$ means that the term
is false for every $h\in E$. Each input is evaluated to a single point, and each hole ranges over its side
of $E$. A comparison is decided only when it has the same result for all values in the two intervals, and
the Boolean connectives follow Kleene's logic. For an $\textsf{ite}$ term, we take the branch selected by
the condition if the condition is decided (\textsc{It-T} and \textsc{It-F}), and the hull of both branches
otherwise (\textsc{It-U}). We write $\Sab(x,E)=\llbracket e\rrbracket^{\sharp}_{x,E}$ for the interval of
the whole sketch. Since the precondition is only over the inputs, we evaluate it concretely.

The semantics has the following three properties, which can be proved by structural induction on the terms
(App.~\ref{app:sem}).

\begin{lemma}[soundness]\label{lem:sound}
For every input $x$, box $E$ and candidate $h\in E$, $\Sk[h](x)\in\Sab(x,E)$.
\end{lemma}
\begin{lemma}[exactness at points]\label{lem:exact}
For every input $x$ and candidate $h$, $\Sab(x,\{h\})=[\Sk[h](x),\Sk[h](x)]$.
\end{lemma}
\begin{lemma}[monotonicity]\label{lem:mono}
For every input $x$ and boxes $E\subseteq E'$, $\Sab(x,E)\subseteq\Sab(x,E')$.
\end{lemma}

\subsection{Synthesis from a Hidden Test Suite}\label{sec:problem-def}

In our setting, the \emph{grader} has a private suite $T$, and only a lower bound $N_0$ on the size of $T$
is public. The \emph{learner} wants to find a candidate that passes $T$, and sends one candidate to the
grader per \emph{round}. The problem is defined as follows.

\begin{definition}[Synthesis from a hidden test suite]\label{def:problem}
Given a public sketch $\Sk$, a public round budget $Q$, a public minimum size $N_0$, and a suite
$T\subseteq\Ins\times\Outs$ with $|T|\ge N_0$ known only to the grader, the learner must return a candidate
$h\in\Sol_T$, report that $\Sk$ is unrealizable for $T$, or report $\bot$ once $Q$ rounds are used up, such
that
\begin{enumerate}
\item[(R1)] \emph{binding soundness}: against any grader, every output of the learner is correct with
  respect to one suite $T^{*}$ of at least $N_0$ distinct tests, which the grader is bound to before the first round;
\item[(R2)] \emph{progress}: against an honest grader, the learner terminates, it reports
  unrealizability only if $\Sol_T=\emptyset$, and it never reports $\bot$ if $Q>|\Holes|$; and
\item[(R3)] \emph{bounded leakage}: against any learner, the information that the learner obtains
  about $T$ over the whole interaction is at most a bound that depends only on public parameters.
\end{enumerate}
\end{definition}

Neither of the two existing approaches meets all of these requirements. Classical CEGIS violates (R3), because
each counterexample is a hidden test. A pass/fail grader violates (R1), because nothing binds its answers to
one suite with at least $N_0$ tests. Here, the minimum size $N_0$ is necessary, because otherwise a grader
could meet (R1) with the empty suite. In contrast, our method satisfies all three requirements, where (R3)
is measured by the min-entropy leakage (Definition~\ref{def:leakage}).

Note that (R2) and (R3) are in conflict with each other. To guarantee that the learner always finishes, the
budget $Q$ has to exceed the size of the hole space. However, with such a large budget, any leakage bound
that grows with $Q$ becomes vacuous. Therefore, we fix $Q$ in advance, and allow a session to end with
$\bot$.

\section{Synthesis with Zero-Knowledge Refutations}\label{sec:method}\label{sec:hidden-suite}

In this section, we first define the statement that the grader proves in each round, and then present our
protocol. After that, we explain how the grader computes the boxes, and discuss the threat model.

\subsection{Refutations and Statement Families}\label{sec:refutation}

\begin{definition}[Refutation]\label{def:refutes}
A test $(x,y)$ \emph{refutes} a box $E\subseteq\Holes$, written $(x,y)\rhd E$, if
$\pre(x)$ holds and $y\notin\Sab(x,E)$. A suite $T$ refutes $E$, written $T\rhd E$, if some test in $T$
refutes $E$.
\end{definition}

\begin{proposition}\label{prop:refute}
(1) If $T\rhd E$, then $E\cap\Sol_T=\emptyset$. (2) $T\rhd\{h\}$ if and only if $h\notin\Sol_T$.
(3) If $(x,y)\rhd E'$ and $E\subseteq E'$, then $(x,y)\rhd E$.
\end{proposition}

\begin{proof}
(1) If $(x,y)\rhd E$ and $h\in E$, then $\Sk[h](x)\in\Sab(x,E)$ by Lemma~\ref{lem:sound}, so
$\Sk[h](x)\neq y$ while $\pre(x)$ holds, and $h$ fails $(x,y)$. (2) By Lemma~\ref{lem:exact},
$(x,y)\rhd\{h\}$ if and only if $\pre(x)$ holds and $\Sk[h](x)\neq y$. (3) This follows from
Lemma~\ref{lem:mono}.
\end{proof}

Proposition~\ref{prop:refute} is useful for three reasons. First, the learner can safely remove a refuted box
from the search space. Second, for every wrong candidate, the grader always has a refuted box to answer with,
since at least the box that contains only this candidate is refuted. Third, every box inside a refuted box is
also refuted by the same test, which means that the grader can start from the candidate and use search to find
a larger box. However, the grader cannot answer with an arbitrary box, because the box must belong to a public
family, which is defined as follows.

\begin{definition}[Statement family]\label{def:family}
A \emph{statement family} $\Fam$ maps each candidate $h\in\Holes$ to a set $\Fam(h)$ of boxes such
that $\{h\}\in\Fam(h)$ and $h\in E$ for every $E\in\Fam(h)$. Its \emph{width} is
$\Phi=\max_{h}|\Fam(h)|$. We consider three families:
\begin{itemize}
\item the \emph{point} family $\Fam_{\mathrm{pt}}(h)=\{\{h\}\}$, with $\Phi=1$;
\item the \emph{dyadic} family $\Fam_{\mathrm{dy}}(h)=\{\prod_k B_k^{\ell_k}(h_k)\mid 0\le\ell_k\le
  L_k\}$, where $L_k=\lceil\log_2(u_k-d_k+1)\rceil$ and
  $B_k^{\ell}(v)=[\,d_k+2^{\ell}\lfloor(v-d_k)/2^{\ell}\rfloor,\
  \min(u_k,\,d_k+2^{\ell}\lfloor(v-d_k)/2^{\ell}\rfloor+2^{\ell}-1)\,]$ is the aligned block of level
  $\ell$ that contains $v$, with $\Phi=\prod_k(L_k+1)$; and
\item the \emph{maximal box} family $\Fam_{\mathrm{mx}}(h)=\{\prod_k[a_k,b_k]\mid d_k\le a_k\le
  h_k\le b_k\le u_k\}$, with $\Phi\le\prod_k(u_k-d_k+2)^2/4$.
\end{itemize}
\end{definition}

The learner can decide whether $E\in\Fam(h)$ by itself, in time linear in the number of holes. For the
dyadic family, the blocks $B_k^0(v)\subseteq B_k^1(v)\subseteq\dots\subseteq B_k^{L_k}(v)=[d_k,u_k]$ are
nested. Thus, a dyadic box is determined by one level per hole. As we will show in
Sect.~\ref{sec:guarantees}, our bound on the leakage depends on the width $\Phi$ of the family.

\subsection{The Protocol $\Pi_k$}\label{sec:hs-protocol}

\newcommand{\Lr}{\textsf{L}:\ }
\newcommand{\Gr}{\textsf{G}:\ }
\begin{algorithm}[t]
\caption{The protocol $\Pi_k$ between the learner (\textsf{L}) and the grader (\textsf{G})}
\label{alg:protocol}
\small\setcounter{algline}{0}
\textbf{Public:} sketch $\Sk$, family $\Fam$, sizes $N_0\le C$, budget $Q$, check period $k$, digest $d$\\
\textbf{Private to \textsf{G}:} suite $T$ with $N_0\le|T|\le C$
\begin{tabbing}
\hspace*{1.6em}\=\hspace{1em}\=\hspace{1em}\=\hspace{1em}\=\kill
\AL\label{ln:commit}\>\Gr sort the tests of $T$ by input as cells $(x,y,1)$, then pad them to $C$ cells with $\real=0$\\
\AL\label{ln:commit2}\>\Gr commit the cells to a ZK read-only memory $M$ and prove $\mathrm{SHA256}(s\,\|\,M)=d$\\
\AL\label{ln:count}\>\Gr prove that $M$ holds at least $N_0$ valid cells with increasing inputs\\
\AL\>\Lr \textbf{if} a proof in lines~\ref{ln:commit2}--\ref{ln:count} fails \textbf{then abort}\\
\AL\>\Lr $\Gamma\gets\emptyset$\quad $\triangleright$ cuts\\
\AL\label{ln:loop}\>\textbf{for} $j=1$ \textbf{to} $Q$ \textbf{do}\\
\AL\label{ln:unreal}\>\>\Lr \textbf{if} $\Holes\setminus\bigcup\Gamma=\emptyset$ \textbf{then} \textsc{Check}();
  \textbf{return} \UNREAL\\
\AL\label{ln:propose}\>\>\Lr $h_j\gets\textsc{Propose}(\Holes\setminus\bigcup\Gamma)$; send $h_j$ to \textsf{G}\\
\AL\label{ln:refuted}\>\>\textbf{if} $T\rhd\{h_j\}$ \textbf{then}\\
\AL\label{ln:round}\>\>\>\Gr $E_j\gets\textsc{Grow}_{\Fam}(h_j,T,\pi)$; send $E_j$ and prove
  $\exists i.\ \mathcal{R}(M[i],E_j)$ in ZK\\
\AL\label{ln:verify}\>\>\>\Lr \textbf{if} the proof fails \textbf{or} $E_j\notin\Fam(h_j)$ \textbf{then abort}\\
\AL\label{ln:cut}\>\>\>\Lr $\Gamma\gets\Gamma\cup\{E_j\}$\\
\AL\>\>\textbf{else}\\
\AL\label{ln:final}\>\>\>\Gr send \NONE{} and prove $\forall i.\ \mathcal{A}(M[i],h_j)$ in ZK\\
\AL\label{ln:return}\>\>\>\Lr \textsc{Check}(); \textbf{if} the proof holds \textbf{then return} $h_j$
  \textbf{else abort}\\
\AL\label{ln:periodic}\>\>\textbf{if} $j\equiv 0 \pmod k$ \textbf{then} \textsc{Check}()\\
\AL\label{ln:budget}\>\textsc{Check}(); \textbf{return} $\bot$\quad $\triangleright$ budget exhausted\\[3pt]
\>\textbf{procedure} \textsc{Check}():\\
\AL\label{ln:check}\>\>close the memory, multiplication and digest checks of the rounds since the last call\\
\AL\label{ln:final-cuts}\>\>\Lr \textbf{if} a check fails \textbf{then abort}; \textbf{else} mark the cuts of these rounds final
\end{tabbing}
\vspace{-8pt}
\end{algorithm}

Algorithm~\ref{alg:protocol} shows our protocol $\Pi_k$ between the learner and the grader. The public
parameters are the sketch $\Sk$, the statement family $\Fam$, the \emph{capacity} $C$ and the minimum size
$N_0$ of the suite, the round budget $Q$, the \emph{check period} $k$, and the digest $d$. The learner stops
without a solution after $Q$ rounds. For the ZK proofs, we use VOLE-based zero knowledge~\cite{quicksilver}
with a designated verifier, i.e., the grader is the prover and the learner is the verifier. While
Algorithm~\ref{alg:protocol} shows the behavior of an honest grader, a malicious grader may send arbitrary
messages. Therefore, our guarantees against a malicious grader (Sect.~\ref{sec:guarantees}) rely only on the
lines executed by the learner.

\paragraph{Setup.}
First, the grader sorts the tests of $T$ by input and pads them to $C$ cells (line~\ref{ln:commit}). Here, a
cell with $\real=1$ holds a real test, whereas the cells after the real tests are padding and have
$\real=0$. As a result, the capacity $C$ is public, but the number of tests $N=|T|$ is not. If a test
violates $\pre$, it does not constrain any candidate, and we assume that the grader has dropped it in advance.

Next, the grader loads the cells into a ZK read-only memory $M$, which fixes the suite and supports reads at a
private index~\cite{twoshuffles}. Since the index of a cell is never revealed, there is no need to shuffle the
cells. The grader also proves that the digest $d$ is the SHA-256 hash of the cells together with a secret
256-bit salt $s$ (line~\ref{ln:commit2}). The digest has been published by the grader for a cohort of
learners, e.g., on its website. Thus, it binds every session of the cohort to the same cells, while the cells
remain hidden as long as $s$ is secret. Note that all learners must see the same digest, e.g., in a public
append-only log. Otherwise, the grader could use different suites for different learners.

Finally, the grader proves that at least $N_0$ cells are valid tests (line~\ref{ln:count}). Here, a cell is
valid if $\mathcal{V}((x,y,\real))\equiv\real=1\wedge x\in\Ins\wedge y\in\Outs\wedge\pre(x)$. The proof also
shows that every flag is a bit, and that the inputs of the valid cells strictly increase in a fixed order.
Because of the strict order, the same test cannot be counted twice. Thus, the proof counts distinct tests
instead of cells, and it reveals only one bit.

\paragraph{Rounds.}
In round $j$, the learner proposes a candidate $h_j$ that is not covered by its cuts $\Gamma$
(line~\ref{ln:propose}). If the suite refutes $h_j$ (line~\ref{ln:refuted}), the grader grows a box
$E_j\in\Fam(h_j)$ that is still refuted by a failing test. Then, it proves in ZK that some committed cell,
which is read at a private index $i$, satisfies the \emph{round relation}
\begin{equation}\label{eq:round}
  \mathcal{R}\bigl((x,y,\real),E\bigr)\;\equiv\;
  \real=1 \;\wedge\; x\in\Ins \;\wedge\; y\in\Outs \;\wedge\; (x,y)\rhd E .
\end{equation}
The proof reveals a single bit. The learner accepts the round only if this bit is~$1$ and
$E_j\in\Fam(h_j)$ (line~\ref{ln:verify}). After that, it adds the cut $h\notin E_j$ (line~\ref{ln:cut}).

\paragraph{Final claim.}
If no test refutes $h_j$, the grader answers \NONE{} and proves the \emph{final claim}, which says that $h_j$
passes every real cell inside the domains (line~\ref{ln:final}):
\begin{equation}\label{eq:final}
  \mathcal{A}\bigl((x,y,\real),h\bigr)\;\equiv\;
  \real\in\{0,1\}\;\wedge\;\bigl(\real=1\wedge x\in\Ins\wedge y\in\Outs \Rightarrow \neg\,(x,y)\rhd\{h\}\bigr).
\end{equation}
Here, the circuit evaluates $\Sab(x,\{h\})$ on every cell, which is exact according to Lemma~\ref{lem:exact},
and reveals one bit for the whole suite. If the cuts cover the entire hole space before a solution is found,
the learner reports \UNREAL{} (line~\ref{ln:unreal}).

All three relations are about the set $T^{*}$ of committed cells that satisfy $\mathcal{V}$. For an honest
grader, $T^{*}$ is the same as $T$. If a cell has $\real=1$ but its input or label is outside of the domains,
it is treated in the same way as a padding cell. Furthermore, \eqref{eq:round} requires $\real=1$, whereas
\eqref{eq:final} checks $\real\in\{0,1\}$. Thus, no cell can escape both relations.

\paragraph{Checks.}
VOLE-based proofs allow the consistency checks to be done in batches. In our protocol, the two parties close
the checks every $k$ rounds (line~\ref{ln:periodic}), before the learner reports \UNREAL{} or $\bot$, and
after the final claim. In each batch, they close the memory checks, after which fresh memories are set up over
the same cells, the multiplication checks, and a digest of the tags of all bits revealed since the last
check (line~\ref{ln:check}). While the learner uses a cut in its search as soon as the cut arrives, it
treats the cut as final only after the check that covers this cut has passed. If a check fails, the learner
aborts (line~\ref{ln:final-cuts}). Thus, there is a trade-off in choosing $k$. A larger $k$ reduces the cost
of the checks, but it also allows a cheating grader to steer the search for a longer time.

\subsection{Growing Boxes}\label{sec:grow}

\begin{algorithm}[t]
\caption{\textmd{$\textsc{Grow}_{\Fam}(h,T,\pi)$}: the grader's box growth for a refuted candidate $h$ and an order $\pi$ of the holes}
\label{alg:grow}
\small\setcounter{algline}{0}
\begin{tabbing}
\hspace*{1.6em}\=\hspace{1em}\=\hspace{1em}\=\hspace{1em}\=\kill
\AL\label{ln:g-init}\>$(x,y)\gets$ a test in $T$ with $(x,y)\rhd\{h\}$;\quad $E=\prod_k[a_k,b_k]\gets\{h\}$\\
\AL\>\textbf{if} $\Fam=\Fam_{\mathrm{pt}}$ \textbf{then return} $E$\\
\AL\label{ln:g-order}\>\textbf{for} each hole $k$ in the order $\pi$ \textbf{do}\\
\AL\>\>\textbf{if} $\Fam=\Fam_{\mathrm{dy}}$ \textbf{then}\\
\AL\label{ln:g-dy}\>\>\>$\ell\gets 0$; \textbf{while} $\ell<L_k$ \textbf{and} $(x,y)\rhd E[k\mapsto B_k^{\ell+1}(h_k)]$
  \textbf{do} $\ell\gets\ell+1$\\
\AL\>\>\>$E\gets E[k\mapsto B_k^{\ell}(h_k)]$\\
\AL\>\>\textbf{else}\hspace{1em}$\triangleright$ $\Fam=\Fam_{\mathrm{mx}}$\\
\AL\label{ln:g-lo}\>\>\>$a\gets\min\{a'\in[d_k,h_k]\mid(x,y)\rhd E[k\mapsto[a',b_k]]\}$
  \quad$\triangleright$ binary search\\
\AL\label{ln:g-hi}\>\>\>$b\gets\max\{b'\in[h_k,u_k]\mid(x,y)\rhd E[k\mapsto[a,b']]\}$
  \quad$\triangleright$ binary search\\
\AL\>\>\>$E\gets E[k\mapsto[a,b]]$\\
\AL\>\textbf{return} $E$
\end{tabbing}
\vspace{-8pt}
\end{algorithm}

The learner accepts any refuted box in $\Fam(h_j)$, and it is up to the grader to choose the box.
Algorithm~\ref{alg:grow} shows how our grader computes a box. First, it picks a test that refutes the
candidate (line~\ref{ln:g-init}), which exists according to Proposition~\ref{prop:refute}(2). Then, it goes
through the holes one at a time, and widens the side of the box for each hole. For dyadic boxes, it raises the
level of the hole as long as the test still refutes the box (line~\ref{ln:g-dy}). For maximal boxes, it uses
binary search to push out the lower and upper bounds of the hole (lines~\ref{ln:g-lo}--\ref{ln:g-hi}). Both
searches are correct because every box inside a refuted box is also refuted
(Proposition~\ref{prop:refute}(3)).

The computed box is maximal for each hole, but it may not have the largest volume. To find a larger box,
\tool runs Algorithm~\ref{alg:grow} from up to six refuting tests, with both $\pi$ and its reverse, and
answers with the largest box. For maximal boxes, it also repeats the passes over the holes until no bound
moves.

\subsection{Threat Model}\label{sec:hs-threat}

We assume that either party may deviate arbitrarily from Algorithm~\ref{alg:protocol}. A malicious grader may
try to make the learner discard a candidate that passes the committed suite, or accept a candidate that fails
the suite. It may also try to change the suite between rounds based on the candidates that it has seen. What
we guarantee is consistency with \emph{one} suite, which is chosen by the grader and fixed before the first
candidate. Note that the grader may always abort.

A malicious learner may try to learn the inputs, the labels or the size of the suite. Toward this end, it may
choose its candidates adaptively, for up to $Q$ rounds. The grader enforces this limit by answering at most
$Q$ candidates per session, each of which must be in $\Holes$. We bound what the learner can learn about the
whole suite over a session. The capacity $C$ and the budget $Q$ are public and fixed per deployment, e.g.,
per product or contest, before any suite is drawn. Different learners may also pool their views, in which case
their bounds add up (Sect.~\ref{sec:guarantees}).

Our threat model has the following limitations. First, while the learner can abort when a check fails, it
cannot prove to others that the grader cheated, because the proofs have a designated verifier. Second,
timing and other side channels are outside of the model. In particular, the search of the grader depends on
the failing tests. We address this issue with a search that does a fixed amount of work
(Sect.~\ref{sec:impl}), and measure its timing in Sect.~\ref{sec:rq3}. Third, we do not consider how well $T$
represents the intended specification, and $N_0$ does not say anything about it. We measure how often the
certified programs overfit the suite in Sect.~\ref{sec:rq1}.

\section{Guarantees}\label{sec:guarantees}

In this section, we show that $\Pi_k$ meets the three requirements of Definition~\ref{def:problem}. We first
consider a malicious grader, and then consider a malicious learner. For the main theorems, we only sketch
the proofs here. The full proofs are in App.~\ref{app:proofs}.

\subsection{Against a Malicious Grader}

Our first theorem states that all statements accepted by the learner are about one suite, which is fixed
during the setup.

\begin{theorem}[one suite]\label{thm:one-suite}
Consider a session with $B$ check batches, $n_{\wedge}$ AND gates, $n_M$ memories, capacity $C$ and at most
$r_k$ reads per memory between checks. Let Assumption~\ref{ass:circuit} (App.~\ref{app:sem}) hold, and let the
hash be modelled as a random oracle, which the grader queries at most $q_H\le 2^{128}/(C+r_k)$ times. For every
grader $G^{*}$, the committed cells determine a suite $T^{*}$ at setup such that, except with probability
$\varepsilon_{\mathrm{sess}}$, $T^{*}$ has at least $N_0$ distinct tests if the learner accepts the setup proof,
every round statement that the learner accepts after a passed check holds for $T^{*}$, and so does every
accepted final claim. Here,
\[
  \varepsilon_{\mathrm{sess}}\;\le\;
  \frac{N_{\mathrm{FS}}\,(C+r_k+2)}{2^{128}}+\frac{6}{2^{127}},
  \qquad N_{\mathrm{FS}}\le \frac{n_{\wedge}}{2^{20}}+B\,(2n_M+2),
\]
where $N_{\mathrm{FS}}$ is the number of challenges, which are sent by the learner. If the challenges are
hashed from the transcript instead, $N_{\mathrm{FS}}$ is replaced by $q_H+N_{\mathrm{FS}}$ in the first bound.
If these statements hold for two sessions that accept the same digest, the two sessions have the same $T^{*}$ unless
SHA-256 collides.
\end{theorem}

\begin{proof}[sketch]
The memory check ensures that every read returns a cell committed at setup, and the gate and digest checks
ensure that every revealed bit is the output of the committed circuit. A false statement may survive these
checks in two cases. First, a challenge may be bad. For the memory check, this means that the challenge is a
root of the product polynomial, whose degree is at most $C+r_k$. This happens with probability at most
$(C+r_k)/2^{128}$ per challenge. When the challenges are hashed, a grader can also search for such a root
offline. Second, if no challenge is bad, the first cheating check passes only if the global key $\Delta$, which
has 127 random bits, is a root of a nonzero polynomial of degree at most~$5$.
\end{proof}

Based on this theorem, we can show that the learner never makes a wrong decision with respect to $T^{*}$.

\begin{theorem}[cut soundness]\label{thm:cut-sound}
Except with probability $\varepsilon_{\mathrm{sess}}$, (1) every checked cut $E_j$ is disjoint from
$\Sol_{T^{*}}$; (2) no candidate in $\Sol_{T^{*}}$ is ever discarded; (3) \UNREAL{} implies
$\Sol_{T^{*}}=\emptyset$; and (4) a returned candidate lies in $\Sol_{T^{*}}$. With $k>1$, at most $k$
cuts are used before their check; if the check fails, the session aborts, so (1)--(4) hold for every
output of the learner.
\end{theorem}

The next theorem is about progress. It holds because every accepted cut contains the current candidate
(line~\ref{ln:verify} of Algorithm~\ref{alg:protocol}), and thus every round removes at least one candidate.

\begin{theorem}[progress]\label{thm:progress}
The learner stops within $|\Holes|+1$ rounds against any grader. Against an honest grader whose test search is
complete, and with $Q\ge|\Holes|+1$, the learner returns a candidate in $\Sol_{T}$, or \UNREAL{} if and only if
$\Sol_T=\emptyset$.
\end{theorem}

With point statements, however, a round removes only one candidate. In this case, the search becomes an
enumeration of the hole space, and the expected number of rounds is as follows.

\begin{proposition}[point cuts are enumeration]\label{prop:enum}
With the point family, a learner that proposes uniformly among the remaining candidates needs
$(|\Holes|+1)/(|\Sol_T|+1)$ rounds in expectation if $\Sol_T\neq\emptyset$.
\end{proposition}

\subsection{Against a Malicious Learner}

We first show that the learner sees nothing beyond the public answers of the grader, and then bound the
information in these answers.

\begin{theorem}[zero knowledge]\label{thm:zk}
For every learner $L^{*}$, its view of a session can be simulated from the public parameters, $L^{*}$'s
own candidates and the grader's public answers (the boxes $E_j$ or \NONE, and the final bit). In
particular, the view reveals the suite size $N_0\le N\le C$ only through the answers. The public digest adds
$q_H/2^{256}$ for $q_H$ random-oracle queries.
\end{theorem}

\begin{proof}[sketch]
We use the simulator of QuickSilver~\cite{quicksilver} with Ferret~\cite{ferret}, which also covers the memory
reads. The padding cells do not affect the answers, because they never satisfy $\real=1$.
\end{proof}

To measure (R3), we use the min-entropy leakage~\cite{smith09}. It measures how much an observation
increases the probability that an attacker guesses a secret correctly in one try.

\begin{definition}[Min-entropy leakage]\label{def:leakage}
Let $T$ be drawn from a prior $\pi$ over suites, and let $V$ be the view of a learner $L^{*}$ in a
session of $\Pi_k$ on $T$. The \emph{min-entropy leakage} of the session is
$\mathcal{L}(T;V)=\log_2\bigl(\sum_{v}\max_{t}\pi(t)\Pr[V{=}v\mid T{=}t]/\max_{t}\pi(t)\bigr)$.
\end{definition}

\begin{theorem}[session leakage]\label{thm:leakage}
Let the grader pick each answer from $\Fam(h_j)\cup\{\NONE\}$, by any strategy, and answer a box only
when its suite refutes it, and let $\Phi$ be the width of $\Fam$. In the VOLE-hybrid model, for every
prior $\pi$ and every adaptive learner with a round budget $Q$ fixed before the session,
\[
  \mathcal{L}(T;V)\;\le\;\log_2\Bigl(2\sum_{t<Q}\Phi^{t}+\Phi^{Q}\Bigr) \;\le\;\log_2 \sum_{t=0}^{Q}\Phi^{t} \;+\; 1
  \quad\text{bits.}
\]
With Ferret~\cite{ferret} in place of the ideal VOLE, the same holds for efficient learners up to an
additive term in the probability of guessing~$T$ that is negligible in the security parameter under the
LPN assumption (App.~\ref{app:learner}).
\end{theorem}

\begin{proof}[sketch]
By Theorem~\ref{thm:zk}, the view is a function of the answers and the coins of the learner. For fixed coins,
at most $2\sum_{t<Q}\Phi^{t}+\Phi^{Q}$ sequences of answers are possible. Then, the theorem follows from the
fact that the min-entropy leakage is at most the logarithm of the number of outputs of a
channel~\cite{smith09,braun09}.
\end{proof}

In other words, the statement of each ZK proof is the output of a channel, and the public family limits the
number of possible outputs. Since the theorem bounds the leakage for every prior, it also bounds the
multiplicative $g$-leakage~\cite{alvim14}. That is, the probability of any guess, e.g., a guess of one
hidden input, increases by a factor of at most $2^{\mathcal{L}}$.

The bound in Theorem~\ref{thm:leakage} counts every box in $\Fam(h)$. However, an honest grader returns only
the boxes that can be computed by its search. For such a grader, we have a tighter bound.

\begin{corollary}[honest grader]\label{cor:honest}
Let the grader answer $h$ with the box that a fixed search, such as $\textup{\textsc{Grow}}_{\Fam}$
(Algorithm~\ref{alg:grow}) or the oblivious search of Sect.~\ref{sec:impl}, returns for $h$ from one test
$(x,y)$ with $x\in\Ins$, $\pre(x)$, $y\in\Outs$ and $(x,y)\rhd\{h\}$. Let $G(h)\subseteq\Fam(h)$ be the
set of these boxes and $\Phi_G=\max_h|G(h)|$. Then Theorem~\ref{thm:leakage} holds with $\Phi_G$ in place
of $\Phi$, for every prior and every adaptive learner, and $\Phi_G\le|\{x\in\Ins\mid\pre(x)\}|\,(|\Outs|-1)$.
\end{corollary}
\begin{proof}
Every answer is in $G(h_j)\cup\{\NONE\}$, and $G$ does not depend on the suite. Thus, we can count the
sequences of answers in the same way as in the proof of Theorem~\ref{thm:leakage}. The bound on $\Phi_G$ is the
number of tests that can refute $\{h\}$, i.e., the number of counterexamples that classical CEGIS can return
for $h$.
\end{proof}

For the three statement families, Theorem~\ref{thm:leakage} gives the following bounds.

\begin{corollary}\label{cor:families}
A session leaks at most $\log_2(2Q+1)$ bits with the point family, and, if at least one hole has more than
one value, at most $Q\sum_k\log_2(L_k+1)+2$ bits with the dyadic family. For maximal boxes, the bound grows by
at most $\sum_k\log_2\bigl((u_k-d_k+2)^2/4\bigr)$ bits per round, where $[d_k,u_k]$ is the domain of hole $k$.
\end{corollary}

\paragraph{Many learners, one suite.}
When several sessions use the same suite, their bounds add up (Corollary~\ref{cor:sessions}). Therefore, the
grader should admit new sessions only as long as the sum of their bounds is at most a public suite budget $B_T$.
After that, it should draw a fresh suite (App.~\ref{app:learner}).

\paragraph{Scope and variants.}
A transcript convinces only the learner of the session (Proposition~\ref{prop:nontransfer}). However, since the
digest is public, every learner can check that its session used the suite of the cohort, and that this suite has
at least $N_0$ distinct tests. What the learners cannot check is whether the grader keeps the budget $B_T$,
which remains an obligation of the grader. If we use PLONK~\cite{plonk} and publish a Merkle root of the suite,
anyone can check a transcript against the root, and the leakage bound is the same. Finally, if the learner can
hand over its search, the grader can synthesize a program from its own suite and prove only the final claim. By
the same argument, this leaks at most $\log_2(|\Holes|+1)$ bits.

\section{Implementation}\label{sec:impl}\label{sec:prototype}

In this section, we describe the implementation of our method in a tool named \tool. Except for the proof
back end, \tool is written in Python.

\paragraph{Sketches and circuits.}
\tool has a single evaluator for the concrete semantics, the interval semantics of Fig.~\ref{fig:semantics}, and
a static bound on the magnitude of the values. For each sketch, it generates C++ code that runs the interval
semantics over the 32-bit authenticated integers of emp-zk~\cite{emptoolkit}, where a comparison returns two
bits that mean ``surely true'' and ``surely false''. Then, it compiles the code into a prover and a verifier. To
make sure that no value wraps around, \tool rejects any sketch whose static bound reaches $2^{30}$. For
bit-vector programs, \tool uses a 64-bit circuit, whose abstract domain tracks the known bits of each value and
joins the options of a choice. Lemmas~\ref{lem:sound}--\ref{lem:mono} also hold for this domain
(App.~\ref{app:sem}).

\paragraph{Suite commitment.}
Each field of the cells is stored in a read-only memory of emp-zk, which follows the construction of Yang and
Heath~\cite{twoshuffles}. In each round, the circuit reads all fields of one cell at a private index, checks
the domains, evaluates $\pre$ and $\Sab(x,E_j)$, and reveals the bit of~\eqref{eq:round}. In the setup proof,
the circuit adds up the flags of the valid cells and compares the sum with $N_0$. It also compares each valid
input with the previous one. In the digest proof, it runs SHA-256 as a Boolean circuit over the salt and the
cells.

\paragraph{Learner and grader.}
The learner stores its cuts as constraints in Z3~\cite{z3}. To propose a candidate, it fixes the holes one at a
time in random order. For each hole, it first tries a random value. If this value is not consistent with the
cuts, it asks Z3 for a value on a random side of the first value. As a result, the proposals are spread out
over the hole space. However, they are not uniform, which means that Proposition~\ref{prop:enum} is only an
approximation for our learner.

The learner checks that $E_j\subseteq\Holes$ before the proof of round $j$, since the static bound above relies
on it. It also checks that $E_j\in\Fam(h_j)$ before it adds the cut. In the runs of Sect.~\ref{sec:eval}, this
second check is done before the proof for point statements and dyadic boxes. For maximal boxes, where it
amounts to checking $h_j\in E_j$, it is done after the proof.

To find a failing test, the grader runs the candidate on every committed test. Thus, its search is complete
in the sense of Theorem~\ref{thm:progress}. As an alternative back end, \tool also generates the relations as
Circom~2 circuits for PLONK~\cite{plonk}, where the suite is a Merkle tree of salted Poseidon hashes.

The learner does not have to trust anything computed by the grader. However, our guarantees assume that the
circuits compute the relations correctly (Assumption~\ref{ass:circuit} in App.~\ref{app:sem}). For the 32-bit
circuits, we check this assumption by translation validation. The generated code is checked once for each
sketch, and the setup code is checked only once, since it is the same for all sketches. The rest of the
implementation is tested.

\paragraph{Challenges and timing.}
In emp-zk, each check challenge is computed by hashing the transcript, which allows a grader to search offline
for a bad challenge. To prevent this attack, \tool lets the learner add 128 fresh random bits to each challenge
after receiving the messages of the grader. This is the default setting of \tool. As a result,
Theorem~\ref{thm:one-suite} holds without the term $q_H$ in the bound.

The running time of the grader may also reveal information, because its default search depends on the suite.
Specifically, the search runs the candidate only on the tests where $\pre$ holds, grows boxes from up to six
failing tests, and stops early whenever possible. To address this issue, we have implemented an oblivious
search, which does the same work in every round. It runs the candidate on all $C$ cells, grows boxes from
exactly six tests, where non-failing tests are used as dummies if there are fewer than six failing ones, and
runs every level and every binary search to its full length. Since each answer is still grown from a single test, all of our bounds remain valid.
However, when the learner measures the time of the rounds, Theorem~\ref{thm:leakage} also requires this search
to run in constant time. This is not the case for our Python prototype, as we will show in
Sect.~\ref{sec:rq3}.

For the VOLE correlations, we use Ferret with the LPN parameters \texttt{ferret\_b12} and \texttt{ferret\_b10}
from emp-ot. The estimated cost of an attack is at least $2^{141}$ operations (App.~\ref{app:learner}).

\section{Experiments}\label{sec:eval}

\subsection{Experimental Setup}\label{sec:eval-setup}

\paragraph{Benchmarks.}
The first set of benchmarks has 16 synthetic sketches that we wrote ourselves, including eight CLIA-style templates and
eight repair tasks, with 81 to $2^{40}$ candidates. For each sketch, we use suites of $N\in\{32,128\}$ uniform inputs,
which are labelled by a reference solution, and set the capacity to $C=N$. The only exception is \texttt{grade}, which has
only 101 inputs in its domain. For this sketch, we use $N=101$ instead of 128.

The second set comes from real test suites, and has the three tasks of IntroClass~\cite{introclass} and the five loop-free
problems of Codeflaws~\cite{codeflaws} that fit our language. For each of them, we wrote a sketch with holes at and around
the fault. Since these benchmarks have two columns of tests, we hide one of them and hold out the other, in both
directions. The capacity is the smallest number in $\{32,64,128\}$ that is enough for the hidden suite.

The third set is from SyGuS-Comp~2018~\cite{sygus}. It has 139 sketches for the PBE\_BV track, which are 64-bit
programs over one input. Each sketch has the shape of a reference term, with a choice at every leaf and every operator, and
has $2^{8.6}$ to $2^{39.8}$ candidates. Note that these sketches are easier than the original problems.

The fourth set has 62 sketches from CodeContests~\cite{alphacode}. For each of them, we translated a loop-free
solution into our language, and used it as the specification on the box spanned by the tests. The holes are at the
mutation points of this solution, and there are $2^{4.3}$ to $2^{29.9}$ candidates. For both SyGuS and
CodeContests, the hidden suite has 32 tests chosen by a seeded shuffle ($C=32$), and the remaining tests are held
out. App.~\ref{app:tables} has more details about the benchmarks.

\paragraph{Protocol parameters.}
We ran every configuration with five seeds. The only exception is point statements on large hole spaces, i.e.,
with more than $2^{20}$ candidates for SyGuS and more than $2^{16}$ candidates for CodeContests, where we used one
seed. The check period is $k=16$, and the learner sends the check challenges. The round budget is public and is
computed from the sketch before any suite is drawn. We set $Q=5{,}000$ for point statements and
$Q=\lceil 2\log_2|\Holes|\rceil$ for boxes. Here, the factor~2 was chosen from $\{1,2,4,8\}$ based on pilot runs
with other seeds (Table~\ref{tab:factor}). A run stops after $Q$ rounds or after 300\,s (120\,s for point
statements).

\paragraph{Baselines.}
We compare \tool with two baselines. The first one is \emph{classical CEGIS}, which runs the same learner with a
grader that returns a failing test in each round. The second one is \emph{synthesis on the grader's side}, which
runs the code of the learner on the suite of the grader as one Z3 query, with a time limit of 300\,s. After that,
it commits the suite in the same way as $\Pi_k$ and proves the final claim once, which leaks at most
$\log_2(|\Holes|+1)$ bits.

\paragraph{Measures.}
We say that a run is \emph{solved} if its final claim is verified, and that it is \emph{correct} if the program
also meets the full specification. To decide whether a program is correct, we check it exhaustively, with Z3, or on
all examples whenever possible, and on 20{,}000 random inputs otherwise. To measure the leakage, we use the
\emph{session bound}, which is the bound of Theorem~\ref{thm:leakage} at the budget $Q$. We compare it with the
\emph{suite entropy} $H_T=\log_2\binom{d}{N}$, which is the min-entropy of a set of $N$ inputs drawn uniformly from
the $d$ inputs that satisfy $\pre$. For the real suites, however, $H_T$ is only a scale. Therefore, our main
yardstick is the difference between the session bound and the $\log_2(|\Holes|+1)$ bits of synthesis on the grader's
side.

\paragraph{Environment.}
We ran all experiments in a Docker container (Ubuntu 24.04) on a computer with a 6-core AMD Ryzen~5 5600X CPU and
32\,GB of memory, with up to four jobs at a time. To obtain reliable timing results, we ran one job at a time in the
experiments on the check period, the proof cost of the exact relation, the two kinds of challenges, and the timing
of the grader's search.

We have evaluated \tool on four sets of benchmarks. Our experiments were designed to answer the following
research questions:
\begin{itemize}
\item RQ 1: How effective is \tool in synthesizing programs from hidden test suites within a round
  budget fixed in advance, compared with classical CEGIS and with synthesis on the grader's side?
\item RQ 2: How much does a session reveal about the hidden suite with each statement family?
\item RQ 3: How efficient is \tool, i.e., what is the cost of a certified round with each proof back end
  and check period?
\end{itemize}

\subsection{Results for Answering RQ 1}\label{sec:rq1}

\begin{table}[t]
\caption{RQ 1: solved runs, with the runs whose program is correct on the full specification in
brackets. SyGuS and CodeContests have 303 and 206 point runs.}
\label{tab:summary}
\centering\small\setlength{\tabcolsep}{3.4pt}
\begin{tabular}{@{}lrr rrr rr@{}}
\toprule
 & & & \multicolumn{3}{c}{\tool} & \multicolumn{2}{c}{baselines} \\
\cmidrule(lr){4-6}\cmidrule(l){7-8}
Benchmarks & Tasks & Runs & point & dyadic & max.\ box & grader-side & CEGIS \\
\midrule
Synthetic    & 16  & 160 & 66 (39)   & 109 (48)  & 132 (68)  & 160 (103) & 160 (95) \\
IntroClass   & 3   & 30  & 30 (12)   & 30 (10)   & 30 (7)    & 30 (9)    & 30 (12) \\
Codeflaws    & 5   & 50  & 38 (24)   & 50 (28)   & 50 (30)   & 50 (35)   & 50 (30) \\
CodeContests & 62  & 310 & 184 (157) & 217 (173) & 264 (192) & 310 (206) & 310 (204) \\
SyGuS        & 139 & 695 & 85 (85)   & 19 (19)   & 27 (27)   & 688 (686) & 695 (695) \\
\bottomrule
\end{tabular}
\end{table}

\begin{figure}[t]
\centering
\input{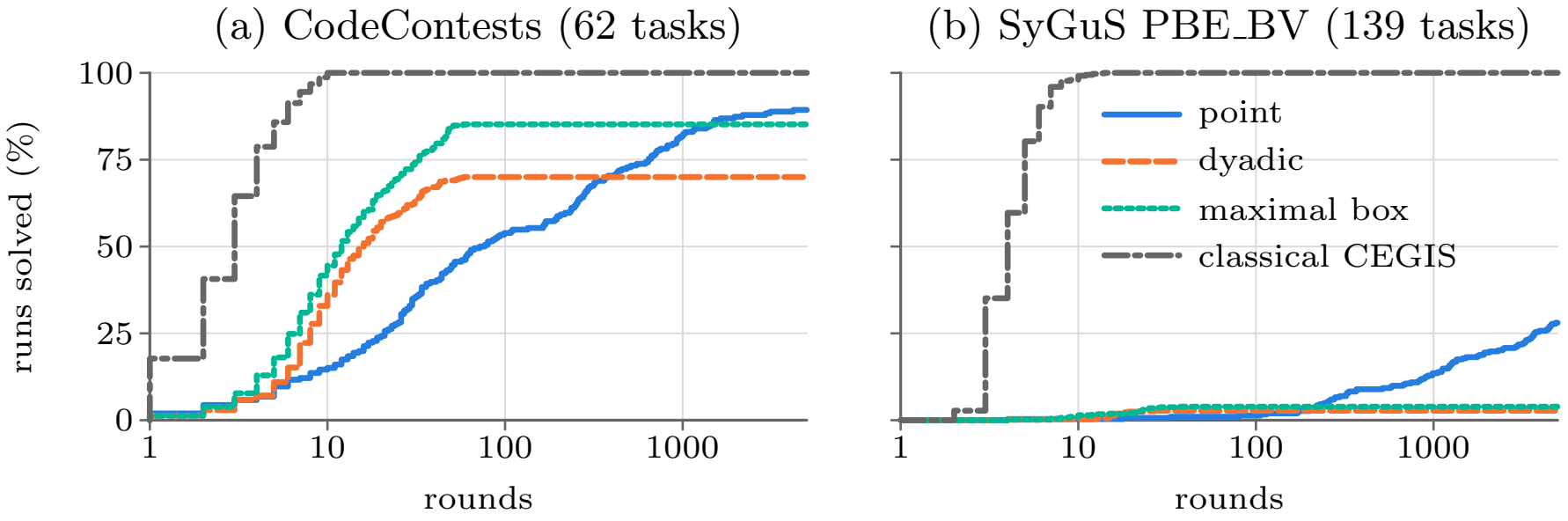}
\caption{RQ 1: percentage of runs solved within a given number of rounds, over all runs of each
benchmark set; curves end at the budget.}
\label{fig:rounds}
\end{figure}

\begin{table}[t]
\centering
\caption{\tool on benchmarks derived from SyGuS-Comp~2018 (PBE\_BV)
and CodeContests, with $C=32$ hidden tests and the fixed budget of
Sect.~\ref{sec:eval-setup}.
\emph{Sol.}: runs whose final claim is verified.
\emph{Corr.}: runs whose program satisfies the whole specification.
\emph{Held}: runs whose program passes every held-out test.
\emph{Rounds}: median over solved runs.
\emph{Bits}: median session bound at the budget (grader: $\log_2(|\Holes|+1)$).
\emph{${<}H_T$}: runs whose bound is below the suite entropy
(SyGuS $H_T=1{,}930$ bits; CodeContests median 498).
Point runs use five seeds for up to $2^{20}$ (SyGuS) or $2^{16}$
(CodeContests) candidates, and one seed above that.
\emph{grader} is synthesis on the grader's side, and \emph{reveal} is classical CEGIS, which shows each
counterexample to the learner.}
\label{tab:large}
\setlength{\tabcolsep}{4pt}
\begin{tabular}{@{}l rrrr rrr@{}}
\toprule
mode & runs & Sol. & Corr. & Held & Rounds & Bits & ${<}H_T$ \\
\midrule
\multicolumn{8}{@{}l}{\emph{SyGuS PBE\_BV}: 139 tasks, $\log_2|\Holes|$ 8.6--39.8 (median 24.8)} \\
point & 303 & 85 & 85 & 85 & 1{,}111 & 13.3 & 303 \\
dyadic & 695 & 19 & 19 & 19 & 16 & 1{,}113 & 615 \\
box & 695 & 27 & 27 & 27 & 19 & 1{,}622 & 455 \\
grader & 695 & 688 & 686 & 686 & -- & 24.8 & 695 \\
reveal & 695 & 695 & 695 & 695 & 4 & -- & -- \\
\midrule
\multicolumn{8}{@{}l}{\emph{CodeContests}: 62 tasks, $\log_2|\Holes|$ 4.3--29.9 (median 12.5)} \\
point & 206 & 184 & 157 & 163 & 51 & 13.3 & 204 \\
dyadic & 310 & 217 & 173 & 181 & 10 & 288 & 200 \\
box & 310 & 264 & 192 & 204 & 10 & 376 & 165 \\
grader & 310 & 310 & 206 & 230 & -- & 12.5 & 300 \\
reveal & 310 & 310 & 204 & 232 & 3 & -- & -- \\
\bottomrule
\end{tabular}
\end{table}

First, we present the experimental results that answer RQ 1. They are shown in Table~\ref{tab:summary}, where
Columns 1--3 show the benchmark set, the number of tasks and the number of runs, Columns 4--6 show the results of
\tool with each statement family, and Columns 7--8 show the results of the two baselines.
Fig.~\ref{fig:rounds} shows the number of rounds, and Table~\ref{tab:large} has more details for SyGuS and
CodeContests. In all of these runs, all checks and final claims were verified.

On CodeContests, each statement family solves most of the runs within the budget. Specifically, maximal boxes solve
264 of 310 runs, dyadic boxes solve 217 of 310 runs, and point statements solve 184 of 206 runs. The median number of
rounds is 10 for boxes and 51 for point statements (Fig.~\ref{fig:rounds}a). On the synthetic sketches, maximal
boxes, dyadic boxes and point statements solve 132, 109 and 66 of the 160 runs, with a median of 12, 17 and 496
rounds, respectively. Here, point statements finish mostly when the hole space is small, which is consistent with
Proposition~\ref{prop:enum}. On the real suites, the boxes solve all runs, whereas point statements leave some of the
runs unsolved on two Codeflaws problems.

On SyGuS, however, the budget for boxes is too small (Fig.~\ref{fig:rounds}b). Dyadic and maximal boxes solve only 19
and 27 of the 695 runs, while point statements solve 85 of 303 runs. To see whether more rounds would help, we also
ran both box families with $Q=2{,}000$ and seed 0. In this case, they solve 93 and 114 of the 139 tasks, but the
median session bound increases to about 44{,}500 and 64{,}900 bits.

Both baselines solve more runs and return more correct programs than \tool. On CodeContests, for example, they return
206 and 204 correct programs, whereas \tool returns at most 192. This is consistent with our expectation, because
synthesis on the grader's side has direct access to the suite, and classical CEGIS reveals a hidden test in every
round. The median number of rounds of classical CEGIS is between 3 and 5 on the five benchmark sets of
Table~\ref{tab:summary}.

\paragraph{Interval versus exact refutation.}
Since the interval semantics over-approximates the outputs, the grader may miss a box in which every candidate fails the
test. To evaluate the impact, we replaced the interval relation with the exact relation, i.e., every candidate in $E$
fails the test, and computed maximal boxes on 47 CodeContests tasks (235 runs). With the exact relation, the boxes are
larger in 79\% of the rounds, and 228 instead of 216 runs are solved. However, to prove the exact relation in ZK, the
circuit has to run every candidate in $E$. We estimate that an exact session would take 18 minutes at the 90th percentile
and 16 hours at most, whereas a session with intervals takes at most 48\,ms. On the 31 sessions for which the estimated
time exceeds 10 minutes, intervals solve 26 runs and the exact relation solves 29. Thus, the interval semantics solves
slightly fewer runs, but its proofs are much cheaper. App.~\ref{app:more} explains how we obtained the estimates.

\paragraph{Correctness of the certified programs.}
While every solution provably passes the committed suite, it may still be incorrect. On the real suites, only 29 of 90
solutions for IntroClass and 82 of 138 solutions for Codeflaws are correct. The reason is that some of these suites
admit many wrong programs. For example, the four tests of Codeflaws 124-A admit 420 candidates, but only 12 of them are
correct (Table~\ref{tab:enum}). This is the overfitting problem known from test-based program
repair~\cite{smith2015cure}, and it is not caused by our proofs. In fact, the two baselines are correct in only 44 and 42
of their 80 runs on the real suites, and in 59--66\% of their runs on the synthetic sketches and CodeContests.

\begin{table}[t]
\caption{A learner with its own tests on CodeContests (62 tasks, five seeds, 310 runs per row). The grader
holds the 32 hidden tests $T_G$ of the main runs. The learner holds 32 further held-out tests $T_L$, chosen by a
second seeded split, which constrain its proposals. \emph{Alone} and \emph{pooled} are randomized candidates that are
consistent with $T_G$, with $T_L$, or with both, i.e., synthesis on the side that holds the tests. A program is
correct if Z3 proves it equivalent to the reference on the input box. \emph{One round} counts the runs whose first
candidate passes $T_G$, where the grader sees only the final program. \emph{Bound} is the bound of
Theorem~\ref{thm:leakage} on $T_G$ at the budget fixed in advance (median over tasks, as in
Table~\ref{tab:large}). It does not cover what the candidates reveal about $T_L$, which we count along the runs in
Sect.~\ref{sec:rq1}. The bottom part shows the correct programs in the runs where the first candidate of the learner
fails $T_G$, for each configuration on the same task and seed. The median of $H_{T_L}$ is 498 bits.}
\label{tab:private}
\centering\footnotesize
\begin{tabular}{@{}lrrrr@{}}
\toprule
Configuration & Solved & Correct & One round & Bound (bits) \\
\midrule
grader alone ($T_G$) & 310 & 209 & -- & -- \\
learner alone ($T_L$) & 310 & 199 & -- & -- \\
pooled ($T_G\cup T_L$ on one side) & 310 & 241 & -- & -- \\
\tool, point, both private & 310 & 240 & 237 & 13.3 \\
\tool, dyadic, both private & 307 & 242 & 234 & 288 \\
\tool, maximal box, both private & 309 & 236 & 238 & 376 \\
\midrule
\tool, maximal box, no $T_L$ (Table~\ref{tab:summary}) & 264 & 192 & -- & -- \\
\bottomrule
\end{tabular}

\smallskip
\begin{tabular}{@{}lrrrrr@{}}
\toprule
First candidate fails $T_G$ & Runs & \tool & grader alone & learner alone & pooled \\
\midrule
point & 73 & 39 & 32 & 5 & 39 \\
dyadic & 76 & 46 & 37 & 8 & 44 \\
maximal box & 72 & 36 & 34 & 4 & 40 \\
\bottomrule
\end{tabular}
\end{table}

\paragraph{A learner with its own tests.}
In practice, the learner may have its own tests. To evaluate this case, we gave the learner 32 further held-out tests
$T_L$ for each CodeContests task. The results are shown in Table~\ref{tab:private}. When both suites are private, maximal
boxes, dyadic boxes and point statements solve 309, 307 and 310 of the 310 runs, and return 236, 242 and 240 correct
programs. This is about the same as pooling both suites on one side, which returns 241 correct programs.

In 234 to 238 runs per family, the first candidate of the learner already passes $T_G$. Therefore, we take a closer look
at the other 72 to 76 runs, which are shown at the bottom of Table~\ref{tab:private}. In these runs, the first candidate
is correct in only 4 to 8 runs, and synthesis with $T_G$ alone is correct in 32 to 37 runs. In contrast, \tool is
correct in 36 to 46 runs, which is close to the 39 to 44 runs of pooling both suites.

Although the learner never sends $T_L$, its candidates depend on $T_L$ and thus may reveal information about it. To
estimate this information, we count the programs that are left open before each candidate along a run. This gives a median
of 15 to 16 bits. However, this count is not a bound, and it reaches all of $T_L$ (median 498 bits) in 28 to 37 runs per
family. Proposition~\ref{prop:learnerside} gives a bound for any grader, whose median is 312 bits for boxes. For point
statements, the median is 62{,}351 bits unless the learner caps its rounds (App.~\ref{app:more}).

\paragraph{Answer to RQ 1.}
To summarize, each statement family solves most of the runs on CodeContests and on the real suites, and the boxes also
solve most of the runs on the synthetic sketches. On SyGuS, however, \tool solves only a small part of the runs within the
budget. The baselines solve more runs, but they require one side to reveal its tests or to hand over its search. Even
when a program is certified, it may be incorrect if the suite is weak. When the learner has private tests, \tool returns
a correct program about as often as pooling both suites on one side.

\subsection{Results for Answering RQ 2}\label{sec:rq2}

\begin{figure}[t]
\centering
\input{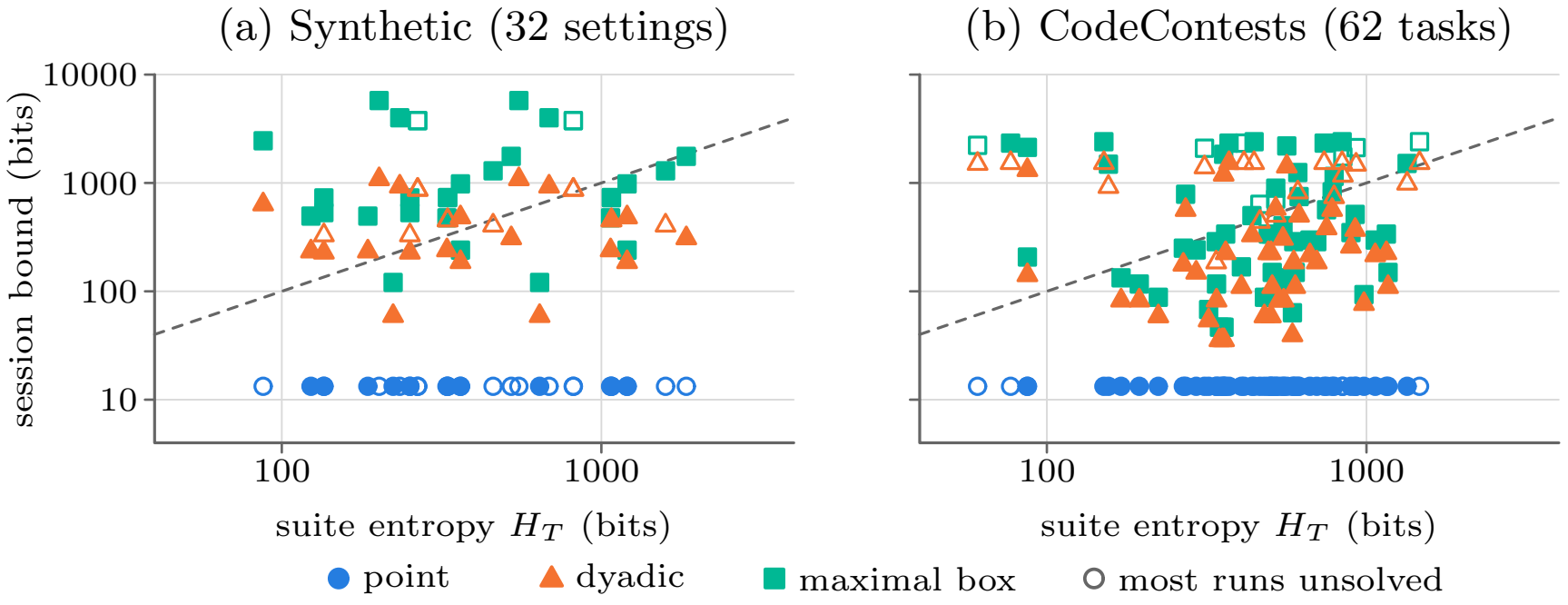}
\caption{RQ 2: session bound at the budget against the suite entropy $H_T$ per synthetic setting and
CodeContests task (medians over seeds); below the diagonal, the bound is below $H_T$. Hollow: most runs
unsolved. Three settings with $H_T<40$ bits are not shown.}
\label{fig:leak}
\end{figure}

Next, we present the experimental results that answer RQ 2. Fig.~\ref{fig:leak} compares the session bounds with the suite
entropy. For point statements, the bound is $\log_2(2Q+1)=13.3$ bits, which is below $H_T$ in 31 of the 32 synthetic
settings, 13 of the 16 real settings, 204 of the 206 CodeContests runs, and all of the 303 SyGuS runs.

For dyadic and maximal boxes, the bound grows by about $\log_2\Phi$ bits per round. On the synthetic sketches, the median
bounds are 438 and 857 bits, and they are below $H_T$ in only 14 and 10 of the 32 settings. On the real suites, the bounds
are between 72 and 3{,}340 bits, and they are above $H_T$ in 13 of the 16 settings for each family. The results are better
on CodeContests, where the 32 hidden tests carry a median of 498 bits, and the hole space of a task has a median of
$2^{12.5}$ candidates. Here, the median bounds are 288 and 376 bits, which are below $H_T$ in 200 and 165 of the 310 runs
(Fig.~\ref{fig:leak}b). In these runs, the bounds are not vacuous.

\paragraph{Comparison with synthesis on the grader's side.}
Synthesis on the grader's side leaks at most $\log_2(|\Holes|+1)$ bits, which is 6.0 to 40 bits on the synthetic and real
sketches. The bounds for dyadic and maximal boxes are larger in every setting. The median differences are 420 and 839 bits
on the synthetic sketches, and 276 and 363 bits on CodeContests. The bound for point statements is smaller than that of
the baseline in 46 of the 206 CodeContests runs and 253 of the 303 SyGuS runs. However, this is the case only where
$2Q+1<|\Holes|+1$.

\paragraph{Honest graders.}
The session bound holds for every strategy of the grader. For an honest grader, Corollary~\ref{cor:honest} lowers the bound
for maximal boxes on 11 of the 16 synthetic sketches (App.~\ref{app:tables}).

\paragraph{Exposure of single tests.}
Our bounds are about the entire suite, and no statement family can hide each single test. This is because, when a candidate
is wrong on only one input, refuting this candidate identifies the input. We measure how often this happens in
App.~\ref{app:tables}.

\paragraph{Choosing between points and boxes.}
In terms of correctness, the three families are close to each other. Among the runs with private tests that need more than
one round, 39 are correct with point statements, 36 with maximal boxes, and 46 with dyadic boxes. In terms of the number
of rounds, the difference is mostly in the long runs. While the median is 3 rounds for boxes and 4 rounds for point
statements, the longest solved run has 45 rounds with boxes and 415 rounds with point statements. At the same time, the
bound increases from 13.3 bits for point statements to 376 bits for maximal boxes. Therefore, boxes are suitable when
rounds are costly and the suite serves only a few sessions, while point statements are suitable when there is a submission
limit, because the purpose of such a limit is to prevent the participants from probing the tests. However, if a learner
with point statements caps its rounds to protect its own tests, it solves only 46 of the 73 runs that need more than one
round.

\paragraph{Answer to RQ 2.}
To summarize, a session reveals at most 13.3 bits with point statements. Boxes reduce the number of rounds, but their
bounds are higher than that of synthesis on the grader's side by hundreds of bits.

\subsection{Results for Answering RQ 3}\label{sec:rq3}

\begin{table}[t]
\caption{RQ 3: PLONK and VOLE-ZK on the same relations. The VOLE-ZK numbers are from 11 synthetic sketches with
point statements and maximal boxes, both suite sizes and three seeds. The PLONK numbers are from one run of \texttt{guard}
(3 rounds and the final claim) and one run of \texttt{max2} (36 rounds without the final claim), both with maximal boxes,
$N=32$ and seed 0. The two PLONK runs and the VOLE-ZK runs were done at the same time.}
\label{tab:backends}
\centering\small\setlength{\tabcolsep}{4pt}
\begin{tabular}{@{}lll@{}}
\toprule
 & PLONK (snarkjs, BN254) & VOLE-ZK (emp-zk) \\
\midrule
Prove and verify a round & 10.6--18.9\,s and 15--18\,ms & 0.1--2.9\,ms (both) \\
Final claim, $N=32$ & 160\,s, 1\,GB proving key & 1--257\,ms \\
Communication & 0.8\,KB per proof & 1.7\,MB $+$ 4.7\,KB per round \\
Verifier & anyone, offline & learner only \\
\texttt{max2}, box, 36 rounds & 662\,s (rounds only) & 1.2\,s (with final claim) \\
\bottomrule
\end{tabular}
\end{table}

\begin{table}[t]
\centering
\caption{RQ 3: cost of closing the VOLE-ZK checks every $k$ rounds. The numbers are medians over 90 runs with 3
seeds: \texttt{abs} and \texttt{median3} with point statements, \texttt{guard}, \texttt{max2} and
\texttt{tax\_factored} with maximal boxes, all at $N=32$, and \texttt{tax\_factored} at $N=128$. We leave
\texttt{guard} out of the ranges, because it is solved in 3 rounds. \emph{Added ms per round} is the time of the
periodic checks divided by the number of rounds. \emph{KB per round} is all traffic, including the setup, divided by the
number of rounds. All checks passed.}
\label{tab:checks}
\begin{tabular}{@{}lrrr@{}}
\toprule
$k$ & ms per check & added ms per round & KB per round \\
\midrule
1   & 4.2--7.6  & 4.2--7.6 & 33--88 \\
4   & 5.9--9.3 & 1.5--2.3 & 14--59 \\
16  & 7.9--11.1 & 0.3--0.7 & 9--57 \\
64  & 11.5--14.7 & 0.0--0.2 & 8--50 \\
end only & --  & 0        & 8--56 \\
\bottomrule
\end{tabular}
\end{table}

Finally, we present the experimental results that answer RQ 3. We first compare the two proof back ends, and then evaluate
the check period, the challenges, the timing of the grader's search, and the setup proofs.

\paragraph{Proof back ends.}
Table~\ref{tab:backends} compares PLONK with VOLE-ZK. Since the PLONK back end is slow, we ran it on only two sketches.
With the same learner and seed, both back ends prove the same statements. PLONK needs 10.6--18.9\,s per round, and 160\,s
for the final claim at $N=32$, whereas VOLE-ZK needs only milliseconds per round, and at most 475\,ms for the final claim
at $N=128$. Therefore, we used VOLE-ZK in all other experiments.

\paragraph{Check period.}
Table~\ref{tab:checks} shows the cost of closing the checks every $k$ rounds. The checks add 4.2--7.6\,ms per round when
$k=1$, but only 0.3--0.7\,ms per round when $k=16$. In the runs of Table~\ref{tab:summary}, where $k=16$, a round took at
most 7.3\,ms on the synthetic and real suites, and a median of 1.1 and 1.2\,ms on CodeContests and SyGuS. The time of a
session is dominated by the learner's search.

\paragraph{Challenges.}
We also compared learner-sent challenges with hashed challenges on 48 pairs of runs. In all of these pairs, the answers are
the same, and the median time per round is 0.32\,ms with learner-sent challenges and 0.33\,ms with hashed challenges.

\paragraph{Timing of the grader's search.}
To see whether the time of the grader's search depends on the suite, we used a fixed-against-random timing
test~\cite{dudect} with 2{,}000 measurements for each synthetic sketch and each box family. The time of the default search
depends on the suite in 20 of the 32 settings ($|t|>4.5$, up to 50), and the difference is up to 2.1 times. The oblivious
search takes up to 8.6 times as long, and its time still depends on the suite in 14 of the 32 settings ($|t|\le 32$).
However, the difference is only 0.1--0.9\%. The reason is that the integer arithmetic of Python is not constant-time
(App.~\ref{app:more}).

\paragraph{Setup proofs.}
The setup proofs run once per session, and their cost does not depend on $N_0$. In the runs of Table~\ref{tab:summary}, with up
to four jobs at a time, the count of distinct tests took at most 546\,ms and the digest took at most 210\,ms. We also measured
them in a separate benchmark, where each of the 16 synthetic sketches has $N=32$ tests in $C=128$ cells. In this case, they
took at most 190\,ms and 108\,ms, respectively. To check that a grader cannot overstate the size of its suite, we ran the
count with $N_0=N+1$ and with a repeated test. On all of the 16 synthetic sketches and the 10 SyGuS sketches that we tried,
the proof was rejected in both cases (App.~\ref{app:more}).

\paragraph{Answer to RQ 3.}
To summarize, a certified round takes only milliseconds with VOLE-ZK, while PLONK is practical only for short sessions on
small suites.

\subsection{Threats to Validity}\label{sec:eval-threats}

Our evaluation has limitations. First, some parts of our implementation were evaluated only partially. We ran the oblivious
search only on the synthetic sketches, tested a cheating grader only by tampering with proofs and boxes, and applied
translation validation only to the 32-bit sketches. Except for the 48 runs with hashed challenges, the learner sent the
challenges in every run, and $\varepsilon_{\mathrm{sess}}\le 2^{-107.1}$. Second, we have not evaluated a person or a language
model as the learner. Third, our language has no loops, arrays or division, which limits the coverage of our benchmarks. Only
3 of the 6 IntroClass tasks, 5 of the 1{,}284 Codeflaws problems and 75 of the 13{,}610 CodeContests problems fit the language.
This is the main threat to external validity. Finally, our holes are at the fault or at the mutation points of a known
solution, which means that a solution always exists. This may not be the case in practice.

\section{Related Work}\label{sec:related}

\paragraph{Inductive synthesis.}
Our method is based on CEGIS~\cite{solar-lezama06}. Existing variants of CEGIS, such as CEGIS modulo
theories~\cite{cegist}, assume that there is an oracle that reveals counterexamples~\cite{jha-seshia17}, whereas the
grader in our method never reveals them. A point statement corresponds to an equivalence query~\cite{angluin87} that
is answered with ``no'' but without a counterexample, which is similar to the restricted generators of Braverman et
al.~\cite{braverman26}. There are also techniques that prune the candidates using static analysis of partial
programs~\cite{so17}, abstraction refinement~\cite{blaze18}, conflict-driven learning~\cite{neo18}, or abstract
interpretation~\cite{yoon23}. Our boxes are used for the same purpose. However, the example that justifies the pruning
is hidden from the learner, and it is replaced by a proof. Finally, there are techniques for proving
unrealizability~\cite{hu19unreal,kim23unreal}, i.e., no program in a grammar meets a public specification, whereas our
method gives this verdict for a hidden suite.

\paragraph{Zero-knowledge proofs about programs.}
Fang et al.~\cite{fang21zksa} propose a method for proving in ZK the result of a static analysis of a secret program. In
contrast, the program is public in our setting, and the input is secret. ZK-ProVer~\cite{zkprover25} certifies a
verification result while hiding the violating input. ZKUNSAT~\cite{zkunsat22} and ZKSMT~\cite{zksmt24} prove
unsatisfiability and the validity of SMT formulas, respectively. Cheesecloth~\cite{cheesecloth} and ZEE~\cite{zee26} prove
that a hidden input triggers a bug, and South et al.~\cite{south24} prove the score of a hidden model on public data. What
is different in our work is that the proofs are used to guide a synthesis procedure. At a high level, our grader may be
viewed as a certifying algorithm~\cite{mcconnell11certifying} whose witness is hidden. We also use translation
validation~\cite{pnueli98tv,necula00tv} to check our circuits.

\paragraph{Adaptive reuse of a holdout set.}
The reusable holdout~\cite{dwork15science,dwork15nips} and the Ladder~\cite{blum15ladder} limit the overfitting to a
holdout set by adding noise to the answers or making the answers coarser. In our setting, the answers must be exact,
because otherwise they cannot justify the cuts. Therefore, we do not change the answers, but bound the information that
they leak.

\paragraph{Quantitative information flow.}
Our bound on the leakage is obtained by counting the outputs of a channel~\cite{smith09,braun09}. The same idea has been
used to analyze adaptive attackers~\cite{kopf07,boreale15} and countermeasures against timing attacks~\cite{kopf09}, and
$g$-leakage~\cite{alvim12} provides finer measures. To the best of our knowledge, no prior work chooses the statement of a
ZK proof in order to bound what the proof reveals. There are also techniques for privacy-preserving runtime
verification~\cite{henzinger25} and for synthesis with privacy against an observer~\cite{kupferman24}. However, there is no
learner in these settings.

\section{Conclusion}\label{sec:conclusion}

We have presented a method for synthesizing programs from hidden test suites, where the grader answers each candidate
with a box of hole values, together with a ZK proof that some hidden test refutes the entire box. We have proved that all
checked answers are consistent with one committed suite, and that the public statement family bounds the information
revealed by a session. Our experimental results show that a certified round takes only milliseconds. With point
statements, a session reveals at most 13.3 bits about the hidden suite. With larger boxes, the learner needs fewer
rounds, but the bound on the leakage is also larger. Our method is suitable for learners whose search cannot be moved to
the grader, e.g., because they have private tests. However, a certified program is guaranteed only to pass the hidden
suite, and thus may still be wrong when the suite is weak.

\section*{AI Statement}
AI tool Claude was used to help write and test parts of the code of \tool, and audit and improve the writing.

\bibliographystyle{splncs04}
\bibliography{main}

\appendix

\section{Full Proofs}\label{app:proofs}

In this appendix, we prove the statements of Sect.~\ref{sec:guarantees}. We start with the abstract semantics
(App.~\ref{app:sem}) and the memory check (App.~\ref{app:rom}). Then, we prove the guarantees against a malicious grader
(App.~\ref{app:sound}) and against a malicious learner (App.~\ref{app:learner}).

\subsection{The Abstract Semantics}\label{app:sem}

We use the interval semantics of Fig.~\ref{fig:semantics}. It is implemented in \texttt{semantics.py}, and the circuit
mirrors this implementation. Fix a concrete input $x$ and a nonempty box $E$. We prove the three lemmas for every subterm at
once. For an integer term $e$, let $I_E(e)$ be its abstract value on $E$, and let $e[h]$ be its concrete value for a candidate
$h$. For a Boolean term $b$, let $(t_E,f_E)$ be its abstract value on $E$, and let $b[h]$ be its concrete value.

\begin{proof}[of Lemma~\ref{lem:sound}]
We show that, for every $h\in E$, $e[h]\in I_E(e)$ for integer terms, and $t_E\Rightarrow b[h]$ and $f_E\Rightarrow\neg b[h]$
for Boolean terms. The base cases are immediate.

For $+$, $-$ and $\times$, this is the soundness of interval arithmetic. If $a\in[\ell_1,u_1]$ and $c\in[\ell_2,u_2]$, then
$a+c$, $a-c$ and $a\cdot c$ are in the result. The last one holds because $a\cdot c$ is bilinear, and thus attains its
extremes over the rectangle at a corner.

For $<$, if $u_1<\ell_2$, then $a\le u_1<\ell_2\le c$ for the concrete values, and thus $a<c$. If $\ell_1\ge u_2$, then
$a\ge\ell_1\ge u_2\ge c$, and thus $\neg(a<c)$. The proof for $\le$ is similar. For $=$, two equal single points imply $a=c$,
and two disjoint intervals imply $a\ne c$. The Kleene connectives preserve the claim by case analysis.

Finally, consider $\mathsf{ite}(b,e_1,e_2)$. If $t_E$ holds, then $b[h]$ holds, and $e[h]=e_1[h]\in I_E(e_1)$. The case of
$f_E$ is symmetric. Otherwise, $e[h]$ is either $e_1[h]$ or $e_2[h]$, and both are in the hull.
\end{proof}

\begin{proof}[of Lemma~\ref{lem:exact}]
We show that, for $E=\{h\}$, $I_E(e)=[e[h],e[h]]$ for integer terms and $(t_E,f_E)=(b[h],\neg b[h])$ for Boolean terms. In
this case, every leaf is a single point, and interval operations on single points return the single point of the concrete
result. A comparison of two single points $a$ and $c$ is always decided. For $<$, we have $t=(a<c)$ and $f=(a\ge c)$, and for
$=$, we have $t=(a=c)$ and $f=(a\ne c)$. On decided values, the Kleene connectives are the same as the Boolean connectives.
Therefore, every condition of an $\mathsf{ite}$ term is decided, and the hull is never taken.
\end{proof}

\begin{proof}[of Lemma~\ref{lem:mono}]
Let $E\subseteq E'$, where both boxes are nonempty. We show that $I_E(e)\subseteq I_{E'}(e)$, $t_{E'}\Rightarrow t_E$ and
$f_{E'}\Rightarrow f_E$. For the leaves, this holds because the sides of $E$ are in the sides of $E'$. Interval operations are
monotone in their arguments.

For $<$, if $u'_1<\ell'_2$, then $u_1\le u'_1<\ell'_2\le\ell_2$. The proofs for the $f$ part and for $\le$ are similar. For $=$,
if both intervals over $E'$ are the same single point, then the nonempty intervals over $E$ inside them are also this point.
If the intervals are disjoint over $E'$, they are also disjoint over $E$. The Kleene connectives are monotone in $t$ and $f$.

Finally, consider an $\mathsf{ite}$ term. If the condition is decided over $E'$, it is decided in the same way over $E$, and
the claim follows from the claim for the branch. If the condition is undecided over $E'$, the result over $E'$ is the hull of
$I_{E'}(e_1)\supseteq I_E(e_1)$ and $I_{E'}(e_2)\supseteq I_E(e_2)$, which contains every possible result over $E$.
\end{proof}

\paragraph{The known-bits domain.}
The 64-bit sketches of Sect.~\ref{sec:eval} (SyGuS) use a second abstract semantics. Here, an abstract value is a pair $(z,o)$
of 64-bit masks with $z\wedge o=0$, where $z$ has the bits known to be~$0$ and $o$ has the bits known to be~$1$. It represents
the set $\gamma(z,o)=\{v \mid v\wedge z=0,\ v\wedge o=o\}$. The sketch language has the constants, the input, $\mathsf{not}$,
shifts by the constants $1$, $4$ and $16$, $\mathsf{and}$, $\mathsf{or}$, $\mathsf{xor}$, $+$ modulo $2^{64}$,
$\mathsf{if0}(c,k,e_1,e_2)$, which tests $c=k$, a choice among options selected by a hole, and a hole that ranges over an
interval.

The transfer functions are those of tristate numbers~\cite{tnum22}. The logical operators and the shifts are handled bitwise.
For~$+$, a bit is known if both operand bits and the carry into this bit are known. Here, the carry is known to be~$0$ if it is
$0$ in the largest possible sum, and it is known to be~$1$ if it is $1$ in the smallest possible sum. This is sound because the
carry into a bit is monotone in the lower bits of the operands. For $\mathsf{if0}$, a branch is taken when $c$ is fully known to
equal~$k$, or when some known bit of $c$ differs from~$k$. Otherwise, the result is the join $(z_1\wedge z_2,\,o_1\wedge o_2)$ of
the two branches. The join is also used for the options that the box allows. For a hole over $[\ell,u]$, the known bits are the
common prefix of $\ell$ and $u$.

Lemmas~\ref{lem:sound}--\ref{lem:mono} hold for this domain, with $\gamma$ in place of the interval. Soundness holds because
every transfer function is sound for its operator, and the abstraction of a hole contains $[\ell,u]$. Exactness holds because,
for a single input and a single candidate, every leaf is fully known ($z\vee o=2^{64}-1$), and each transfer function maps fully
known arguments to the exact result, which is again fully known. For $+$, both partial sums are $o_1+o_2$ in this case, and thus
every carry is known. Monotonicity holds because every transfer function is monotone in $\gamma$, and a smaller box selects fewer
options and gives each hole a longer known prefix. Therefore, Proposition~\ref{prop:refute} and Theorem~\ref{thm:cut-sound} also
hold for the 64-bit sketches. Their circuit is covered by Assumption~\ref{ass:circuit} with 64-bit words. In this case, we do not
need an argument about wrap-around, since $+$ is modular in both the circuit and the semantics.

\paragraph{Circuit faithfulness.}
The circuit for integer sketches works on 32-bit words, and the circuit for bit-vector sketches works on 64-bit words. We make one
assumption about these circuits. For the 32-bit circuit, we discharge the assumption for the generated code of each sketch by
translation validation, and check the fixed setup code once. The 64-bit circuit is validated only by tests.

\begin{assumption}\label{ass:circuit}
On any committed words $(x,y,\real)$ and any public box $E\subseteq\Holes$,
the round circuit outputs~$1$ if and only if relation~\eqref{eq:round}
holds, and the final circuit for $h$ outputs~$1$ on all cells if and only
if claim~\eqref{eq:final} holds, where words are read as signed integers and
$\Sab$ and $\Sk$ are evaluated over $\mathbb{Z}$; for the 64-bit circuit, words are bit vectors,
$\Sk$ is evaluated modulo $2^{64}$, and $\Sab$ is the known-bits semantics defined above.
The count circuit outputs~$1$ if and only if every flag is a bit, the inputs of the cells that satisfy
$\mathcal{V}$ strictly increase, and at least $N_0$ cells satisfy $\mathcal{V}$; the digest circuit reveals
$\mathrm{SHA256}(s\,\|\,M)$ of the committed words.
\end{assumption}

In the circuit, the domain tests are evaluated first and are conjoined with the rest. For each 32-bit sketch, we use Z3 to prove
the following properties for all $x\in\Ins$, all words $y$ and all boxes $E\subseteq\Holes$:
\begin{itemize}
\item[(E)] The generated code, read with the two's-complement word semantics of emp-zk, computes $\Sab(x,E)$ and $\pre$ in
  32-bit words.
\item[(O)] Every intermediate value of $\Sab(x,E)$ over $\mathbb{Z}$ lies in $[-2^{31},2^{31})$, so 32-bit evaluation agrees with
evaluation over $\mathbb{Z}$ node by node.
\item[(D)] The generated domain test holds if and only if $x\in\Ins$ and $y\in\Outs$.
\end{itemize}
Our checker parses the generated C++ code with its own parser, and builds $\Sab$ from Fig.~\ref{fig:semantics}. It does not share
any code with the generator. The checker proved (E), (O) and (D) for 85 of the 86 sketches with 32-bit circuits (synthetic,
IntroClass, Codeflaws and CodeContests), in at most 139\,s each. For the remaining one, which is the CodeContests sketch 876-A, it
proved (E) and (D), but (O) reached the time limit of 600\,s. We also applied the checker to 80 mutants of the generated code. It
rejected 78 of them, and Z3 proved that the other 2 are equivalent to the original code. One of them compares a constant 2 with a
value in $\{0,1\}$, and the other one is in a branch that the concrete input always decides.

The count loop is the same for every sketch. Only $\pre$ and the domain test inside $\mathcal{V}$ come from the generated code. The
loop has the following invariant after cell $j$. First, \emph{seen} holds if and only if some cell up to $j$ is valid, and
\emph{last} is the input of the last valid cell. Second, \emph{all} holds if and only if every flag up to $j$ is a bit and the valid
inputs up to $j$ strictly increase. Third, the counter is the number of valid cells up to $j$, which is at most $C<2^{31}$. A valid
cell keeps \emph{all} if and only if \emph{seen} is false or the input of the cell exceeds \emph{last} in the lexicographic order
computed by the comparison chain. Since strictly increasing inputs are distinct, an accepted count proves that there are at least
$N_0$ distinct valid tests.

To check the loop, we transcribed it statement by statement into Z3. For 1 to 3 inputs and both word sizes, we proved that one step
from any state is the step of this specification, and that the counter cannot overflow. We also proved that the comparison chain is
a strict order (irreflexive and transitive), which means that an input that exceeds \emph{last} also exceeds every earlier valid
input. Thus, the invariant is inductive for every number of cells. In addition, we proved that the whole loop is equivalent to the
specification for up to 8 cells (48 cases, at most 3.1 minutes each). Finally, we tested the compiled circuits on 2{,}000 random
layouts of three 32-bit sketches with 1 to 3 inputs and one SyGuS sketch. The layouts have 1 to 16 cells, including repeated,
unsorted and out-of-domain cells and bad flags. In every case, the count circuit agreed with a reference count, and the digest
circuit agreed with a reference SHA-256.

The conjunctions in~\eqref{eq:round} and~\eqref{eq:final} and SHA-256 itself are tested but not proved. The 64-bit circuit does not
need an overflow argument, since $\Sk$ and the known-bits domain are both modulo $2^{64}$. Its domain tests compare 64-bit words as
unsigned integers. When a domain test fails, the conjunction is~$0$ no matter what the rest computes. Our test suite compares the
circuit with \texttt{semantics.py} on random and boundary inputs, and checks that tampered witnesses are rejected.

\paragraph{Validation of the circuits.}
We tested the semantics on 1{,}500 random pairs $(x,E)$ for each synthetic sketch. In all of these tests, $\Sk[h](x)\in\Sab(x,E)$
holds for a random $h\in E$, the point run is exact, and an enclosing box gives an enclosing interval. The 64-bit domain is sound on
1.8 million sampled boxes and inputs. Furthermore, a prover that flips a revealed bit is rejected at the next check, and a plaintext
check of every proved round agrees with the proof. However, these tests do not prove Assumption~\ref{ass:circuit} for the 64-bit
circuit, or for the conjunctions around the generated part. Therefore, the learner has to trust the checker, Z3, these conjunctions,
emp-zk and SHA-256, and, for the 64-bit circuit, the generator. Since the learner runs all of them by itself, it does not have to
trust anything computed by the grader.

\subsection{The Read-Only Memory}\label{app:rom}

Each field of the cells is stored in a read-only memory of emp-zk with $C$ cells, which follows the construction of Yang and
Heath~\cite{twoshuffles}. A record of the memory is a triple (value, address, version), which is packed injectively into one element
of $\mathbb{F}_{2^{128}}$. Since the address takes at most 7 bits ($C\le 128$), the value takes 32 or 64 bits, and the version takes
at most 14 bits, a record has fewer than 128 bits for both circuits.

During the setup, the prover \emph{writes} $(v_i,i,0)$ for every cell $i<C$, where $v_i$ is the committed value and $i$ is public. A
lookup at a private address $a$ \emph{reads} a record $(v,a,s)$, whose value and version are committed by the prover, and writes
back $(v,a,s+1)$. At the check, the teardown reads one record $(v'_i,i,s'_i)$ per cell, whose value and version are also committed.
Since versions are $\tau$-bit words of the circuit, they are computed modulo $2^{\tau}$. We require $2^{\tau}>r_k$, where $r_k$
bounds the number of lookups between two checks. For a read-only memory, the construction of Yang and Heath needs only one shuffle,
which proves that the reads and the writes form the same multiset.

\begin{lemma}[memory]\label{lem:rom}
If the reads and the writes of a memory with at most $r_k$ lookups are equal multisets, then every lookup at address $a$ returns
$v_a$, and in particular $a<C$.
\end{lemma}

\begin{proof}
Fix an address $a$ and a value $w$ such that $a\ge C$ or $w\ne v_a$. We show that no lookup reads address $a$ with value $w$. Let
$R$ be the multiset of versions of the lookup reads with address $a$ and value $w$, and let $D$ be the multiset of versions of the
teardown reads with address $a$ and value $w$, so $|D|\le 1$. No write of the setup has address $a$ and value $w$, and a write-back
has the same address and value as its read. It follows that the writes with address $a$ and value $w$ have exactly the versions
$R+1$. Since the two multisets are equal, we have $R\uplus D=R+1$ modulo $2^{\tau}$. By comparing the sizes, we have $D=\emptyset$
and $R=R+1$. If $R$ were nonempty, it would be closed under adding $1$, and thus contain all $2^{\tau}$ residues modulo $2^{\tau}$.
However, this is impossible because $|R|\le r_k<2^{\tau}$. Therefore, $R=\emptyset$.
\end{proof}

A round reads all of the $n_M$ memories at the same private address. By Lemma~\ref{lem:rom}, it reads the fields of one committed
cell. After a check, fresh memories are set up over the same committed cells, so every batch reads the same cells. The final claim
reads the committed cells directly.

\subsection{Against a Malicious Grader}\label{app:sound}

\paragraph{Model.}
We work in the hybrid model with an ideal VOLE functionality. In this model, the learner receives a global key $\Delta$ and keys $K_i$,
and the grader receives committed values $x_i$ and tags $M_i=K_i+x_i\Delta$. The key $\Delta$ is uniform over the $2^{127}$ elements of
$\mathbb{F}_{2^{128}}$ whose lowest bit is~$1$, since emp-zk fixes this bit. Ferret~\cite{ferret} realises this functionality against a
malicious grader. Our proof also allows the functionality to accept one guess of $\Delta$ from a malicious grader, where a wrong guess
aborts the session.

In emp-zk, each check challenge is $\mathsf{RO}(\textit{domain},\textit{sid},\textit{digest})$, where \textit{digest} hashes the
transcript so far. \tool also absorbs 128 random bits, which the learner draws and sends after the messages of the grader. The hashed
challenges of emp-zk are still available by setting the variable \texttt{ZK\_INTERACTIVE\_CHALLENGES} to 0. We model the hash, and the generator that expands a
challenge into fold coefficients, as a random oracle.

Let $N_{\mathrm{FS}}$ be the number of challenges in a session. There is one challenge for each automatic AND-gate check, which
happens every $2^{20}$ AND gates. Furthermore, each batch has at most $2n_M+2$ challenges, which are the permutation challenge and
the product-proof seed of each memory, and the challenges of the AND-gate and multiplication checks. A memory whose records span
more than one block would add a folding seed, but our records fit one block. Since the digest check does not need a challenge, we
have $N_{\mathrm{FS}}\le n_{\wedge}/2^{20}+B(2n_M+2)$. Since each memory holds one field of the cells, and our sketches have at most
six inputs, we have $n_M\le 8$. Our script \texttt{soundness\_bound.py} charges $2\cdot 8+4=20$ challenges per batch.

\paragraph{Checks and their errors.}
We say that a check is \emph{cheating} if the committed values that it covers violate its relation. That is, some AND or multiplication
gate is wrong, the reads and writes of some memory differ as multisets, a product proof is false, or some revealed value differs from the
committed one. A cheating check may pass in the following cases.
\begin{itemize}
\item \emph{Folds.} The AND-gate check, the multiplication check and the product proof fold the errors with independent coefficients
  $\chi_i$. For a fixed nonzero error vector, the fold vanishes for a $2^{-128}$ fraction of the challenges. If the fold does not vanish,
  the check passes only if $\Delta$ is a root of a nonzero polynomial. The degree of this polynomial is at most $2$ for the first two
  checks, and at most $5$ for the product proof. The latter multiplies five authenticated values at a time, so a wrong product leaves its
  error on $\Delta^5$~\cite{quicksilver}.
\item \emph{Permutation.} Assume that there are $n=C+t\le C+r_k$ records on each side, where $t$ is the number of lookups. If the two
  multisets differ, $\prod_i(r-a_i)-\prod_i(r-b_i)$ is a nonzero polynomial in $r$ of degree at most $n$. Therefore, at most a
  $(C+r_k)/2^{128}$ fraction of the challenges $r$ hide the difference. For the other challenges, the product proof certifies a
  false statement, which is covered by the previous item.
\item \emph{Digest.} For each batch, the grader sends one hash of the tags of the revealed values. If a value $x$ is revealed as
  $x'\ne x$, the learner uses $K+x'\Delta=M+\Delta$ in its own hash. This means that the string hashed by the learner is different
  for each value of $\Delta$. The check passes only if the hash of this string is the one sent by the grader.
\end{itemize}

\begin{proof}[of Theorem~\ref{thm:one-suite}]
The committed cells fix $T^{*}$ before the first candidate. We first bound the probability that some challenge is bad, and then bound the
probability that a cheating check passes when no challenge is bad.

\emph{Bad challenges.} We say that a challenge is bad if the fold or the permutation polynomial of a cheating check vanishes for
this challenge. Since the committed state is fixed before the challenge, an answer of the random oracle is bad with probability at
most $(C+r_k)/2^{128}$, which is the largest fraction above. With hashed challenges, the grader may query the oracle $q_H$ times in
advance, so there are at most $q_H+N_{\mathrm{FS}}$ answers in total, and one of them is bad with probability at most
$(q_H+N_{\mathrm{FS}})(C+r_k)/2^{128}$. With learner-sent challenges, each of the $N_{\mathrm{FS}}$ challenges depends on 128 bits
that the learner draws after the state is fixed. The grader may still guess these bits. However, among its $q_H$ queries, the
expected number of bad answers is at most $q_H(C+r_k)/2^{128}$, and the learner selects each of them with probability at most
$2^{-128}$. Since $q_H\le 2^{128}/(C+r_k)$, this adds at most $2^{-128}$ per challenge. In total, some challenge is bad with
probability at most $N_{\mathrm{FS}}(C+r_k+1)/2^{128}$.

\emph{The first cheating check.} Assume that no challenge is bad. Honest checks pass for every $\Delta$, and the learner aborts at
the first check that fails. Therefore, until the first cheating check, the grader sees only the VOLE outputs, which are independent
of $\Delta$, and passing checks, which carry no information about $\Delta$. If the grader uses its guess of $\Delta$, the guess is
correct with probability at most $2^{-127}$. Otherwise, $\Delta$ is uniform given the view of the grader, and there are two cases.

First, assume that the first cheating check is a fold or a product proof. It passes only if $\Delta$ is a root of a nonzero polynomial of
degree at most $5$, which is fixed by the view of the grader. This happens with probability at most $5/2^{127}$.

Second, assume that the first cheating check is a digest check. If the grader has not queried the oracle on the string hashed by the
learner, the two hashes are equal with probability $2^{-256}$. Otherwise, the string is one of the queries of the grader whose
answer is the hash that it sent. Each of these queries determines one value of $\Delta$. Since two different queries have the same
answer with probability $2^{-256}$, the largest set of queries that share one answer has an expected size of at most
$1+q_H^2/2^{257}\le 2$, and the check passes with probability at most $2/2^{127}+2^{-256}\le 5/2^{127}$.

In total, the grader succeeds in this step with probability at most $6/2^{127}$. If the first cheating check fails, the session aborts,
and the learner outputs nothing that depends on the statements covered by the check.

\emph{No cheating check.} If no check is cheating, every check relation holds. Then, by Lemma~\ref{lem:rom}, every round reads one
committed cell. The AND and multiplication checks make every gate output equal to the function of its committed inputs, and the
digest check makes every revealed bit equal to the committed output. With Assumption~\ref{ass:circuit}, every accepted round bit
means that relation~\eqref{eq:round} holds for some committed cell, and every accepted final claim means that claim~\eqref{eq:final}
holds for all of them, so both hold for $T^{*}$. An accepted setup proof means that at least $N_0$ cells satisfy $\mathcal{V}$ and
that their inputs strictly increase, so $T^{*}$ has at least $N_0$ tests with distinct inputs.

The sum of the two probabilities is at most the bound in the theorem. Finally, the digest proof reveals the SHA-256 hash of the salt and
the committed words. If two sessions accept the same $d$ with different cells, they exhibit a collision of SHA-256.
\end{proof}

\paragraph{Numbers.}
We use \texttt{soundness\_bound.py} to evaluate the bound for every run. With learner-sent challenges, it is at most $2^{-107.1}$ in every
run, and at most $2^{-109.7}$ on SyGuS and CodeContests. The assumption $q_H\le 2^{128}/(C+r_k)$ allows more than $2^{115}$ queries in all
of our runs. With hashed challenges, the grinding term $q_H(C+r_k+2)/2^{128}$ dominates. For $q_H=2^{64}$, it is at most $2^{-56.8}$ in the
runs with $k=16$ ($C\le 128$ and $r_k\le k$, so $C+r_k+2\le 146$), at most $2^{-52.5}$ in the study of~$k$, and at most $2^{-51.7}$ in the
end-only runs of the backend comparison ($C+r_k+2\le 5130$). On SyGuS and CodeContests ($C+r_k+2\le 50$), it is at most $2^{-58.4}$. Since
grinding is possible only with hashed challenges, \tool lets the learner send them, at the cost of one message per challenge.

\begin{proof}[of Theorem~\ref{thm:cut-sound}]
Assume the event of Theorem~\ref{thm:one-suite}.

(1)~An accepted and checked round bit means that some committed cell $(x,y,1)$ satisfies $x\in\Ins$, $y\in\Outs$, $\pre(x)$ and
$y\notin\Sab(x,E_j)$, so $(x,y)\in T^{*}$. By Lemma~\ref{lem:sound}, $\Sk[h](x)\neq y$ for every $h\in E_j$. Therefore,
$E_j\cap\Sol_{T^{*}}=\emptyset$.

(2)~The learner discards a candidate only when it is in a checked cut. By~(1), it never discards a candidate in $\Sol_{T^{*}}$.

(3)~The learner returns \UNREAL{} only when the cuts cover $\Holes$, and only after closing every pending check, so all of these
cuts are checked. By~(1), $\Sol_{T^{*}}=\emptyset$.

(4)~The learner returns $h_j$ only after accepting claim~\eqref{eq:final} for $h_j$ and the check after it, so the claim holds for
every cell. Since the cells of $T^{*}$ satisfy $\pre(x)$ and the premise of the claim, i.e., $\real=1$, $x\in\Ins$ and $y\in\Outs$,
we have $\Sk[h_j](x)=y$ for every $(x,y)\in T^{*}$, which means that $h_j\in\Sol_{T^{*}}$.

For $k>1$, a cut is used to choose candidates before its check. If the check fails, the session aborts, and the learner outputs nothing
that depends on these cuts. Therefore, (1)--(4) still hold for every output.
\end{proof}

\begin{proof}[of Theorem~\ref{thm:progress}]
Every accepted box contains the current candidate, because the learner checks $h_j\in E_j$. Thus, each round with a box removes a
candidate that has not been removed before, and the learner stops within $|\Holes|+1$ rounds against any grader.

We can say more under the event of Theorem~\ref{thm:one-suite}. If the candidate of a round is in $\Sol_{T^{*}}$ and its box is
accepted, the statement of this round is false. Since the next check catches it and the session aborts, there are at most $k$ such
rounds, all of them in the last batch before an abort. All other rounds with a box remove a candidate outside $\Sol_{T^{*}}$.
Therefore, the learner stops within $|\Holes\setminus\Sol_{T^{*}}|+k$ rounds, which is $|\Holes\setminus\Sol_{T^{*}}|+1$ when $k=1$.

Now assume that the grader is honest. Its suite consists of tests, so $T\subseteq\Ins\times\Outs$. We also assume that the grader
has dropped the tests that violate $\pre$, which does not change $\Sol_T$. As a result, we have $T^{*}=T$, and all proofs are of
true statements and verify. If $h_j\notin\Sol_T$, there is a test $(x,y)\in T$ with $\pre(x)$ and $\Sk[h_j](x)\ne y$. By
Lemma~\ref{lem:exact}, $y\notin\Sab(x,\{h_j\})$. Since $\{h_j\}$ belongs to every family (the dyadic block of level~$0$ is a point),
a complete test search answers with a box. If $h_j\in\Sol_T$, the grader answers \NONE{}, the final claim is true, and the learner
returns $h_j$.

Since every cut is disjoint from $\Sol_T$, the search never runs out of candidates if $\Sol_T\ne\emptyset$. In this case, each round
removes a candidate, and the learner returns a member of $\Sol_T$ within $|\Holes\setminus\Sol_T|+1$ rounds. If $\Sol_T=\emptyset$,
the grader never answers \NONE{}, and the learner returns \UNREAL{} after at most $|\Holes|$ rounds with a box. In both cases, the
budget $Q\ge|\Holes|+1$ is large enough.
\end{proof}

\begin{proof}[of Proposition~\ref{prop:enum}]
With the point family, each round removes exactly $h_j$. Let $n=|\Holes|$ and $s=|\Sol_T|\ge1$. A learner that proposes uniformly
among the remaining candidates proposes them in the order of a uniform random permutation. Each of the $n-s$ wrong candidates
precedes all $s$ solutions with probability $1/(s+1)$, so the expected number of wrong proposals is $(n-s)/(s+1)$. Together with the
round of the first solution, this gives $(n-s)/(s+1)+1=(n+1)/(s+1)$. If $s=0$, the learner stops after $n$ rounds.
\end{proof}

\subsection{Against a Malicious Learner}\label{app:learner}

\begin{proof}[of Theorem~\ref{thm:zk}]
QuickSilver is zero knowledge in the VOLE-hybrid model~\cite{quicksilver}. Its simulator plays the VOLE functionality towards the
learner, and thus knows $\Delta$ and all keys. Every commitment message is uniform, because it is a value masked by a fresh VOLE
output. Every check message is determined by the keys of the learner and the values that the check reveals, so the simulator can
compute it such that the check passes. The memories add only commitments and checks of this kind, and their addresses and values are
never revealed to the learner.

The values revealed in round $j$ are the round bit and, after \NONE{}, the final bit, which are part of the public answers of the grader. The
setup bit is~$1$ for an honest grader with $|T|\ge N_0$, and the revealed digest is the public $d$. With SHA-256 as a random oracle, $d$ is a
uniform string independent of the suite unless the learner queries the oracle on the salt and the cells. This requires the learner to guess the
256-bit salt. Note that the random oracle is a heuristic here, because the circuit evaluates the concrete function SHA-256.

Since the circuit of round $j$ depends only on the public parameters and $E_j$, and the learner chooses $h_j$ from its view so far,
the simulator can run round by round against an adaptive learner. For a malicious learner, the simulator runs the learner as a
subroutine, takes its challenge values from its messages, and computes the hashed parts from the simulated transcript. This gives a
perfect simulation in the hybrid model. When we replace the ideal VOLE by Ferret, which is secure against a malicious receiver of
the keys~\cite{ferret}, the view is computationally indistinguishable.

Finally, neither the circuit nor any message depends on $N$. The padding cells are committed in the same way as the real ones, and differ only
in the committed bit $\real$.
\end{proof}

Before proving Theorem~\ref{thm:leakage}, we explain its assumption on the grader. The grader answers a box only when some committed real cell
inside the domains refutes the box, which means that every round bit is~$1$. If a grader answers with boxes that it cannot support, it reveals
one more bit per round, and the bound would grow by $Q$ bits.

We also explain what happens when we use Ferret instead of the ideal VOLE. Let $\beta$ be the bound of Theorem~\ref{thm:leakage}. In this case,
an efficient learner guesses $T$ with probability at most $2^{\beta}\max_t\pi(t)+\varepsilon$, where $\varepsilon$ is its advantage in
distinguishing Ferret from the ideal functionality. This advantage is negligible under the LPN assumption, and emp-zk instantiates Ferret for
128-bit security. Therefore, the guarantee is capped at about $2^{-128}$ when $2^{\beta}\max_t\pi(t)$ is smaller, as for suites over large
domains.

\begin{proof}[of Theorem~\ref{thm:leakage}]
Let $T$ be drawn from a prior $\pi$, and let $V_{\mathrm{prior}}=\max_t\pi(t)$. The min-entropy leakage is
$\log_2\bigl(V_{\mathrm{post}}/V_{\mathrm{prior}}\bigr)$, where $V_{\mathrm{post}}$ is the probability that the best guess of $T$ from the view of the
learner is correct~\cite{smith09}. By Theorem~\ref{thm:zk}, the view is indistinguishable from $\mathsf{Sim}(\rho,A)$. Here, $\rho$ has the
coins of the learner and the simulator, which are independent of $T$, and $A$ is the sequence of public answers.

Given $\rho$, the candidate $h_j$ is a function of the earlier answers. Thus, the possible sequences of answers form a tree. Each round has at
most $\Phi$ boxes or \NONE{}, \NONE{} is followed only by the final bit, and the budget ends the tree after $Q$ boxes. The learner may also stop
earlier, e.g., when it returns \UNREAL{} or aborts. However, this decision is a function of $\rho$ and the earlier answers, which means that it
can only remove branches from the tree. Therefore, there are at most
$2\sum_{t<Q}\Phi^{t}+\Phi^{Q}\le 2\sum_{t\le Q}\Phi^{t}$ sequences. Let $m=2\sum_{t<Q}\Phi^{t}+\Phi^{Q}$. We have
\[
V_{\mathrm{post}}
=\sum_{\rho}\Pr[\rho]\sum_{a}\max_t \pi(t)\Pr[A=a\mid t,\rho]
\le \sum_\rho\Pr[\rho]\cdot m\cdot V_{\mathrm{prior}}=m\,V_{\mathrm{prior}},
\]
where the inner sum has at most $m$ nonzero terms, and each of them is at most $V_{\mathrm{prior}}$.

A function of $(\rho,A)$, such as the simulated transcript, cannot increase $V_{\mathrm{post}}$. Therefore, the leakage of the
simulated view, which is the view of the learner in the VOLE-hybrid model, is at most $\log_2 m\le\log_2\sum_{t\le Q}\Phi^{t}+1$.
For the real view, we apply Theorem~\ref{thm:zk} for each fixed suite. As a result, any efficient guessing strategy succeeds with
probability at most $m\,V_{\mathrm{prior}}$ plus a negligible term.

The bound holds for every adaptive learner, because it holds for every $\rho$. It also holds for every randomised grader, because the coins of
the grader can be added to the conditioning without changing the count.
\end{proof}

\begin{corollary}[many sessions]\label{cor:sessions}
If $m$ sessions run against the same suite, each with a fresh commitment and a budget fixed before the
first session, and the learners pool their views and choose candidates adaptively across sessions, then
their joint min-entropy leakage about $T$ is at most the sum of the $m$ bounds of
Theorem~\ref{thm:leakage}.
\end{corollary}

\begin{proof}
With fresh commitments, Theorem~\ref{thm:zk} applies to each session, and the pooled view is a function of the coins of the learners
and the concatenated sequences of answers. Given the coins, session $i$ has at most $n_i=2\sum_{t<Q_i}\Phi_i^{t}+\Phi_i^{Q_i}$
possible sequences of answers, no matter what happened before. Therefore, the pooled view takes at most $\prod_i n_i$ values, and
the leakage is at most $\sum_i\log_2 n_i$.
\end{proof}

\paragraph{Suite budgets.}
The budget $Q$ and the family of each session are public before the session starts. However, since the proofs have a designated
verifier, a learner can check only that its session used the suite of the cohort (by the digest). Since it cannot check how many
sessions were admitted, keeping the sum of the admitted bounds within $B_T$ is an obligation of the grader. If the grader keeps it,
Corollary~\ref{cor:sessions} bounds the pooled leakage by $B_T$, no matter how many sessions are admitted.

Since min-entropy leakage increases the probability of guessing the suite by a factor of at most $2^{\mathcal{L}}$, a budget of
$B_T=H_T-\kappa$ keeps this probability below $2^{-\kappa}$ after all pooled sessions. For example, let $\kappa=20$, and consider
sessions with point statements, which have a bound of 13.3 bits each. A synthetic suite admits 5 to 37 sessions at $N=32$, and 12 to
137 sessions at $N=128$. The only exception is the larger suite of \texttt{grade}, which admits no session, because this suite is
its whole domain and $H_T=0$. A CodeContests suite of 32 tests admits a median of 35 sessions. A cohort of 100 sessions needs
1{,}350 bits, which is more than 61 of the 62 CodeContests suites have. Such a cohort needs several suites, e.g., one per group or
per exercise sheet. Note that this is not specific to our proofs. By the same count, an autograder that only answers pass or fail
leaks up to $\log_2(Q+1)$ bits per session, and these bits also add up.

\paragraph{LPN parameters.}
The bit VOLE uses \texttt{ferret\_b12} (dimension $2^{19}$, noise weight 4{,}200, $2^{24}$ samples per round, and a 10-local code), and the
field VOLE uses \texttt{ferret\_b10} (dimension $2^{17}$ and noise weight 2{,}800). According to the estimate of emp-ot, the cheapest counted
attack takes $2^{141.2}$ and $2^{141.3}$ operations, respectively. This is the security parameter of the additive term in
Theorem~\ref{thm:leakage}.

\paragraph{The learner's own data.}
So far, we have considered what the learner learns about the suite. The following proposition is about the other direction, i.e., what the
grader learns about the private data of the learner.

\begin{proposition}[learner side]\label{prop:learnerside}
If the learner's randomness is independent of its private data $D$, then against any grader, also one
whose $k$ unchecked cuts steer the search, the candidates of a session leak at most
$Q\log_2(|\Holes|+1)$ bits about $D$.
\end{proposition}

\begin{proof}
The grader observes a sequence of at most $Q$ candidates, which takes at most $(|\Holes|+1)^Q$ values. The min-entropy leakage is at most the
logarithm of the number of observations~\cite{smith09}.
\end{proof}

\begin{proof}[of Corollary~\ref{cor:families}]
For the point family, we have $\Phi=1$ and $2\sum_{t<Q}\Phi^t+\Phi^Q=2Q+1$, and the bound is $\log_2(2Q+1)$.

For $\Phi\ge2$, we have $\sum_{t\le Q}\Phi^{t}=(\Phi^{Q+1}-1)/(\Phi-1)\le2\Phi^{Q}$, because this is equivalent to
$\Phi^{Q}(\Phi-2)+1\ge0$. Therefore, the bound is at most $Q\log_2\Phi+2$. For the dyadic family, $\Phi=\prod_k(L_k+1)$, which is at
least $2$ if some hole has more than one value.

For the maximal family, a box around $h$ is determined by a lower end in $[d_k,h_k]$ and an upper end in $[h_k,u_k]$ for each hole,
which gives $|\Fam(h)|=\prod_k(h_k-d_k+1)(u_k-h_k+1)$. The two factors are positive and their sum is $u_k-d_k+2$. Therefore, their
product is at most $(u_k-d_k+2)^2/4$, which is reached when the two factors are equal, i.e., when $h_k$ is exactly in the middle of
the domain.
\end{proof}

\begin{proposition}[non-transferability]\label{prop:nontransfer}
The verifier is designated: holding the VOLE correlation, the learner can simulate transcripts for any
statements it likes, so a transcript convinces only the learner, and the learner cannot prove to anyone
else what the suite contains.
\end{proposition}

\begin{proof}
The simulator in the proof of Theorem~\ref{thm:zk} needs only the VOLE outputs of the learner, $\Delta$ and the keys, and it makes
every check pass no matter what values it claims to reveal. As a result, the learner can produce, on its own, a transcript with the
same distribution for any sequence of answers, including answers that are false for every suite. Therefore, a third party who sees a
transcript, and has to trust the learner for the VOLE setup, learns nothing about the suite from it.
\end{proof}

\section{Additional Results}\label{app:tables}

In this appendix, we present the results for each benchmark, followed by additional measurements.

\subsection{Results for Each Benchmark}\label{app:perbench}

Table~\ref{tab:benchmarks} shows the synthetic sketches, Table~\ref{tab:families} shows the results of the three
statement families on the synthetic suites, and Table~\ref{tab:baseline} shows the results of synthesis on the grader's side
on the same suites. Tables~\ref{tab:real} and~\ref{tab:enum} are for the real suites. Table~\ref{tab:factor} shows how we
chose the budget factor, and Table~\ref{tab:exact} shows the leakage of an honest grader.

\paragraph{An honest grader.}
To evaluate Corollary~\ref{cor:honest}, we ran $\textsc{Grow}_{\Fam}$ on \texttt{guard} for every candidate, input and
label (Table~\ref{tab:exact}). For one candidate, the grader can return at most $\Phi_G=17$ dyadic boxes and 53 maximal
boxes, whereas the widths of the two families are 25 and 625. Thus, at $Q=13$, an honest grader leaks at most 53.3 and 74.5
bits to every learner. In comparison, Theorem~\ref{thm:leakage} gives 60.5 and 120.7 bits, and the bound for synthesis on
the grader's side is 6.4 bits.

Even without computing $\Phi_G$, the general bound of Corollary~\ref{cor:honest} is lower than that of
Theorem~\ref{thm:leakage} for maximal boxes on 11 of the 16 sketches. On \texttt{sign}, for example, the bound decreases from
494.5 to 250.9 bits. Note that boxes reveal less than counterexamples only when $\Phi_G$ is much smaller than the number of
counterexamples. This is the case for \texttt{guard}, where the two numbers are 53 and 1{,}617.

\paragraph{Exposure of single tests.}
No statement family can hide each single test. If a candidate $h_j$ is wrong on only one input, then refuting $h_j$
identifies this input. Therefore, we claim bounds only for the entire suite. To measure the exposure of single tests, we
consider an informed attacker, who also learns which test was used in each round. With point statements, dyadic boxes and
maximal boxes, this attacker can identify 0.3, 0.7 and 3.3\% of the 12{,}665 synthetic tests, and 10.9, 8.2 and 9.7\% of
1{,}000 real tests. In comparison, classical CEGIS reveals 6.4\% of these synthetic tests and 24.4\% of these real tests.
Here, the real tests do not include the two suites of the IntroClass task \texttt{grade} (90 tests over five seeds), because
its input domain is too large for us to enumerate.

We can also bound the probability that an attacker guesses a hidden input. After a session with point statements, a guess of
one hidden input is correct with probability at most $2^{13.3}N/d$. This number is below 1 on 33 of the 62 CodeContests
tasks.

\subsection{Further Measurements}\label{app:more}

\paragraph{Exact refutation.}
In Sect.~\ref{sec:rq1}, we compared the interval relation with the exact relation on the 47 CodeContests tasks with
$|\Holes|\le 2^{24}$ (235 runs). Under the exact relation, the maximal boxes are larger in 79\% of the rounds and smaller in
3\% of the rounds. The exact relation solves 228 runs (197 correct) in a median of 7 rounds, whereas intervals solve 216 runs
(189 correct) in a median of 8 rounds.

To estimate the cost of proving the exact relation in ZK, we measured the proof time on boxes of up to 5{,}000 points, and
fitted a linear function of the number of points for each task. The median cost is 0.29\,ms per candidate. To validate this
estimate, we also measured boxes of up to $3.9\cdot10^5$ points on five tasks. The measured time is 0.97 to 1.10 times the
fitted time. According to this estimate, an exact round would take a median of 4.2\,s, compared with 0.6\,ms with intervals,
and an exact session would take a median of 1.7\,s. The median session is shorter than the median round because the long runs
contribute many large rounds. The 31 sessions with an estimated time above 10 minutes come from 7 tasks.

\paragraph{The learner's own tests.}
According to Proposition~\ref{prop:learnerside}, the candidates reveal at most $Q\log_2(|\Holes|+1)$ bits about $T_L$. For
both box families, the median of this bound is 312 bits, and the bound is below $H_{T_L}$ in 185 of the 310 runs. For point
statements, the median is 62{,}351 bits, and the bound is not below $H_{T_L}$ in any run. A learner can protect its tests by
capping its rounds at $\lfloor H_{T_L}/\log_2(|\Holes|+1)\rfloor$, which has a median of 37. This keeps the bound within
$H_{T_L}$. With point statements, dyadic boxes and maximal boxes, 273, 282 and 282 of the 310 runs finish within this cap.
However, most of these runs end in one round. Among the runs with more than one round, only 46 of 73, 58 of 76 and 54 of 72
finish within the cap. Note that the search time of the learner also depends on $T_L$.

\paragraph{Setup proofs.}
We measured the cost of the setup proofs in two ways. The first one is the separate benchmark of Sect.~\ref{sec:rq3}, which
ran up to three jobs at a time. Here, counting the distinct tests takes 6--190\,ms on the synthetic sketches ($C=128$) and
1--2\,ms on the SyGuS sketches ($C=32$), and the digest takes 55--108\,ms and 31--36\,ms. The second one is the sessions of
Table~\ref{tab:summary}, which ran up to four jobs at a time. Here, the count takes a median of 35\,ms on the synthetic sketches
(at most 546\,ms), 16\,ms on CodeContests (at most 180\,ms), and 1.4\,ms on SyGuS (at most 3.0\,ms). The digest takes a
median of 62\,ms (at most 210\,ms), 31\,ms (at most 85\,ms), and 34\,ms (at most 67\,ms), respectively. On the real suites,
the count takes at most 128\,ms and the digest takes at most 110\,ms. Neither of them depends on $N_0$, which we set to $N$.

We also tested whether the count rejects a wrong $N_0$. It rejected $N_0=N+1$ and a repeated test on all of the 16 synthetic
sketches and on the 10 of the 139 SyGuS sketches that we tried. Furthermore, Z3 proves that the code of the count is correct
for up to 8 cells, and both the count and the digest agree with reference code on 2{,}000 random layouts
(App.~\ref{app:sem}). Every session in Sect.~\ref{sec:eval} runs both proofs, and all of them passed. Note that the Z3 calls
of our learner are not deterministic. Thus, a rerun may differ in the number of rounds or in the solution.

\paragraph{Timing.}
We repeated the timing test of Sect.~\ref{sec:rq3} on the oblivious search with $10^5$ measurements per setting (dyadic
boxes). With this number of measurements, the test can detect differences of 0.01--0.02\% of the time
(0.1--0.8\,\textmu s). On \texttt{guard}, the difference is 5.8\,\textmu s or 1.0\% ($|t|=254$). When we rebuild the fixed
suite for every measurement, the difference is 0.7\% ($|t|=196$). Thus, the difference comes from the values and not from
caching. On \texttt{max2}, the difference is 0.1\% ($|t|=31$), and 0.2\% ($|t|=51$) with the rebuilt suite. On
\texttt{max3}, it is 0.1\% ($|t|=42$). Although our search runs the same operations on every suite, the time of integer
arithmetic and comparisons in Python depends on the values. Therefore, if a learner can time many rounds, the grader needs
constant-time code, e.g., over fixed-width words.

\begin{table}[p]
\centering
\caption{Synthetic benchmarks.
\emph{In/holes}: number of inputs and holes.
$\log_2|\Ins|$ and $\log_2|\Holes|$: sizes of the input and hole spaces.
\emph{Bits}: bit length of the static magnitude bound, which is what the
32-bit circuit must hold.
\emph{Dyadic}: $\sum_k\log_2(L_k+1)$, the leakage bound per round of the
dyadic family (Corollary~\ref{cor:families}).}
\label{tab:benchmarks}
\small
\begin{tabular}{@{}llcrrrrl@{}}
\toprule
Benchmark & Kind & In/holes & $\log_2|\Ins|$ & $\log_2|\Holes|$ & Bits & Dyadic & Task \\
\midrule
\texttt{guard}        & repair & 2/2 & 10.7 &  6.3 &  6 &  4.6 & off-by-one guard \\
\texttt{median3}      & CLIA   & 3/6 & 15.0 &  9.5 &  7 &  9.5 & leaves of a median tree \\
\texttt{abs}          & CLIA   & 1/6 &  8.0 & 13.9 &  9 & 12.0 & linear guard and branches \\
\texttt{max2}         & CLIA   & 2/7 & 14.0 & 16.3 &  9 & 14.0 & linear guard and branches \\
\texttt{max3}         & CLIA   & 3/7 & 15.0 & 18.3 &  5 & 13.3 & guard offsets, selectors \\
\texttt{linear3}      & CLIA   & 3/4 & 18.0 & 20.0 & 11 & 10.3 & affine coefficients \\
\texttt{grade}        & repair & 1/4 &  6.7 & 26.6 &  7 & 12.0 & grade thresholds \\
\texttt{saturate}     & repair & 2/2 & 20.0 & 22.0 & 11 &  7.2 & saturating addition \\
\texttt{tax}          & repair & 1/5 & 12.0 & 33.0 & 17 & 13.4 & brackets and rates \\
\texttt{tax\_factored}& repair & 1/5 & 12.0 & 33.0 & 17 & 13.4 & \texttt{tax}, factored \\
\texttt{clamp}        & repair & 1/4 & 10.0 & 40.0 & 10 & 13.8 & bounds and values \\
\midrule
\texttt{absdiff}      & CLIA   & 2/7 & 14.0 & 16.3 &  9 & 14.0 & distance of two inputs \\
\texttt{search2}      & CLIA   & 3/5 & 15.0 & 12.8 &  5 &  9.4 & insertion position \\
\texttt{poly2}        & CLIA   & 1/3 &  8.0 & 15.0 & 19 &  7.8 & quadratic coefficients \\
\texttt{sign}         & repair & 1/4 &  7.7 & 12.8 &  7 &  9.2 & sign thresholds \\
\texttt{shipping}     & repair & 1/5 & 11.0 & 34.0 & 13 & 13.9 & tiered fee \\
\bottomrule
\end{tabular}
\end{table}

\begin{table}[p]
\centering
\caption{Statement families on fresh synthetic suites with VOLE-ZK proofs
(480 runs; no errors, failed checks or failed final claims).
$Q$: dyadic and box budget (point: 5{,}000).
\emph{Sol.}: solved within $Q$, of 10 (both suite sizes, 5 seeds).
\emph{Rnd.}: median rounds at the larger suite, where an unsolved run is counted with the
cap that it hits. \emph{Bits}: session bound at the budget.
\emph{$H_T$}: suite entropy at the larger suite.
$^{a}$\,\texttt{grade} has only 101 inputs, so its larger suite is the whole
domain and $H_T=0$.}
\label{tab:families}
\setlength{\tabcolsep}{2.5pt}
\begin{tabular}{@{}lrr rrr rrr rrr@{}}
\toprule
 & & & \multicolumn{3}{c}{point} & \multicolumn{3}{c}{dyadic} & \multicolumn{3}{c}{maximal box} \\
\cmidrule(lr){4-6}\cmidrule(lr){7-9}\cmidrule(l){10-12}
benchmark & $H_T$ & $Q$ & Sol. & Rnd. & Bits & Sol. & Rnd. & Bits & Sol. & Rnd. & Bits \\
\midrule
\texttt{guard} & 641 & 13 & 10/10 & 19 & 13 & 10/10 & 6 & 60 & 10/10 & 4 & 121 \\
\texttt{median3} & 1{,}203 & 20 & 10/10 & 487 & 13 & 10/10 & 10 & 190 & 10/10 & 10 & 240 \\
\texttt{abs} & 252 & 28 & 10/10 & 453 & 13 & 2/10 & 28 & 336 & 10/10 & 17 & 533 \\
\texttt{max2} & 1{,}075 & 33 & 6/10 & 5{,}000 & 13 & 0/10 & 33 & 462 & 7/10 & 33 & 732 \\
\texttt{max3} & 1{,}203 & 37 & 6/10 & 5{,}000 & 13 & 10/10 & 17 & 492 & 10/10 & 17 & 981 \\
\texttt{linear3} & 1{,}588 & 40 & 0/10 & 5{,}000 & 13 & 3/10 & 40 & 414 & 7/10 & 33 & 1{,}294 \\
\texttt{grade}$^{a}$ & 0 & 54 & 0/10 & 5{,}000 & 13 & 10/10 & 30 & 648 & 10/10 & 13 & 2{,}450 \\
\texttt{clamp} & 552 & 80 & 0/10 & 5{,}000 & 13 & 10/10 & 57 & 1{,}107 & 10/10 & 18 & 5{,}761 \\
\texttt{saturate} & 1{,}844 & 44 & 0/10 & 5{,}000 & 13 & 10/10 & 20 & 315 & 10/10 & 6 & 1{,}760 \\
\texttt{tax} & 817 & 66 & 0/10 & 3{,}995 & 13 & 0/10 & 66 & 884 & 0/10 & 66 & 3{,}760 \\
\texttt{tax\_factored} & 817 & 66 & 0/10 & 3{,}972 & 13 & 0/10 & 66 & 884 & 0/10 & 66 & 3{,}760 \\
\midrule
\texttt{absdiff} & 1{,}075 & 33 & 7/10 & 964 & 13 & 4/10 & 27 & 462 & 8/10 & 27 & 732 \\
\texttt{search2} & 1{,}069 & 26 & 7/10 & 5{,}000 & 13 & 10/10 & 15 & 244 & 10/10 & 10 & 477 \\
\texttt{poly2} & 252 & 30 & 0/10 & 5{,}000 & 13 & 10/10 & 15 & 233 & 10/10 & 6 & 728 \\
\texttt{sign} & 186 & 26 & 10/10 & 279 & 13 & 10/10 & 15 & 238 & 10/10 & 7 & 495 \\
\texttt{shipping} & 686 & 68 & 0/10 & 5{,}000 & 13 & 10/10 & 53 & 947 & 10/10 & 36 & 3{,}996 \\
\midrule
total solved & & & \multicolumn{3}{l}{66/160} & \multicolumn{3}{l}{109/160} & \multicolumn{3}{l}{132/160} \\
\bottomrule
\end{tabular}
\end{table}

\begin{table}[p]
\centering
\caption{Grader-side synthesis (Sect.~\ref{sec:eval-setup}) on the
synthetic suites of Table~\ref{tab:families} (160 runs; no errors or failed
final claims).
\emph{Bits}: $\log_2(|\Holes|+1)$, the leakage bound of the baseline.
\emph{Sol.}, \emph{Corr.}: solved and correct on the full specification, of 10.
\emph{s}: median time per run, including the grader's search and the proof.
For comparison, the last three columns show how many runs of each statement family return a correct program within the
budget.}
\label{tab:baseline}
\setlength{\tabcolsep}{4pt}
\begin{tabular}{@{}l rrrr rrr@{}}
\toprule
 & \multicolumn{4}{c}{grader-side synthesis} & \multicolumn{3}{c}{correct, protocol} \\
\cmidrule(lr){2-5}\cmidrule(l){6-8}
benchmark & Bits & Sol. & Corr. & s & point & dyadic & box \\
\midrule
\texttt{guard} & 6.4 & 10/10 & 7 & 0.16 & 5 & 5 & 6 \\
\texttt{median3} & 9.5 & 10/10 & 10 & 0.22 & 10 & 10 & 10 \\
\texttt{abs} & 13.9 & 10/10 & 8 & 0.23 & 10 & 1 & 5 \\
\texttt{max2} & 16.3 & 10/10 & 8 & 0.30 & 4 & 0 & 5 \\
\texttt{max3} & 18.3 & 10/10 & 6 & 0.23 & 0 & 2 & 4 \\
\texttt{linear3} & 20.0 & 10/10 & 10 & 0.21 & 0 & 3 & 7 \\
\texttt{grade} & 26.6 & 10/10 & 5 & 0.16 & 0 & 5 & 5 \\
\texttt{clamp} & 40.0 & 10/10 & 0 & 0.15 & 0 & 0 & 0 \\
\texttt{saturate} & 22.0 & 10/10 & 1 & 0.15 & 0 & 1 & 1 \\
\texttt{tax} & 33.0 & 10/10 & 10 & 0.36 & 0 & 0 & 0 \\
\texttt{tax\_factored} & 33.0 & 10/10 & 10 & 0.33 & 0 & 0 & 0 \\
\midrule
\texttt{absdiff} & 16.3 & 10/10 & 5 & 0.29 & 6 & 3 & 8 \\
\texttt{search2} & 12.8 & 10/10 & 9 & 0.16 & 4 & 7 & 7 \\
\texttt{poly2} & 15.0 & 10/10 & 10 & 0.21 & 0 & 10 & 10 \\
\texttt{sign} & 12.8 & 10/10 & 4 & 0.15 & 0 & 1 & 0 \\
\texttt{shipping} & 34.0 & 10/10 & 0 & 0.22 & 0 & 0 & 0 \\
\midrule
total & & 160/160 & 103 & & 39 & 48 & 68 \\
\bottomrule
\end{tabular}
\end{table}

\begin{table}[p]
\centering
\caption{Real suites with VOLE-ZK proofs.
\emph{Hidden}: the committed column and its size $N$.
\emph{Sol.}: solved runs out of 15 (3 families, 5 seeds).
\emph{Corr.}: solved runs whose program is correct on the full
specification. Session bounds in bits, at the budget of
Sect.~\ref{sec:eval-setup}. $H_T=\log_2\binom{d}{N}$ for the $d$ inputs in the domain;
104-A (held-out) and 171-D (repair) cover their whole input domain.
479-A's six holes are Boolean, so its dyadic and maximal boxes coincide.}
\label{tab:real}
\setlength{\tabcolsep}{4pt}
\begin{tabular}{@{}llr rr rrr r@{}}
\toprule
task & hidden & $N$ & Sol. & Corr. & point & dyadic & box & $H_T$ \\
\midrule
\multicolumn{9}{@{}l}{\emph{IntroClass}} \\
\texttt{median} & blackbox & 7 & 15/15 & 15/15 & 13 & 190 & 240 & 92.7 \\
\texttt{median} & whitebox & 6 & 15/15 & 0/15 & 13 & 190 & 240 & 80.5 \\
\texttt{smallest} & blackbox & 8 & 15/15 & 2/15 & 13 & 312 & 403 & 144.7 \\
\texttt{smallest} & whitebox & 8 & 15/15 & 0/15 & 13 & 312 & 403 & 144.7 \\
\texttt{grade} & blackbox & 9 & 15/15 & 6/15 & 13 & 1{,}143 & 3{,}340 & 239.1 \\
\texttt{grade} & whitebox & 9 & 15/15 & 6/15 & 13 & 1{,}143 & 3{,}340 & 239.1 \\
\midrule
\multicolumn{9}{@{}l}{\emph{Codeflaws}} \\
104-A & repair & 7 & 10/15 & 6/10 & 13 & 894 & 2{,}314 & 18.9 \\
104-A & held-out & 25 & 10/15 & 10/10 & 13 & 894 & 2{,}314 & 0.0 \\
124-A & repair & 4 & 15/15 & 1/15 & 13 & 286 & 438 & 68.9 \\
124-A & held-out & 50 & 15/15 & 8/15 & 13 & 286 & 438 & 704.3 \\
171-D & repair & 5 & 13/15 & 13/13 & 13 & 260 & 466 & 0.0 \\
171-D & held-out & 4 & 15/15 & 2/15 & 13 & 260 & 466 & 2.3 \\
194-A & repair & 6 & 15/15 & 10/15 & 13 & 175 & 297 & 62.0 \\
194-A & held-out & 38 & 15/15 & 8/15 & 13 & 175 & 297 & 304.1 \\
479-A & repair & 3 & 15/15 & 9/15 & 13 & 72 & 72 & 27.3 \\
479-A & held-out & 29 & 15/15 & 15/15 & 13 & 72 & 72 & 185.7 \\
\bottomrule
\end{tabular}
\end{table}

\begin{table}[p]
\centering
\caption{Whole hole space, enumerated where it has at most $2^{14}$
candidates: candidates that pass each column, with the number that are
correct on the full specification in brackets.}
\label{tab:enum}
\begin{tabular}{@{}lr rrr@{}}
\toprule
task & candidates & pass column A & pass column B & pass both \\
\midrule
\multicolumn{5}{@{}l}{\emph{IntroClass} (A = blackbox, B = whitebox)} \\
\texttt{median}   & 729   & 1 (1)  & 27 (1)    & 1 (1) \\
\texttt{smallest} & 8{,}000 & 32 (8) & 1{,}830 (8) & 32 (8) \\
\midrule
\multicolumn{5}{@{}l}{\emph{Codeflaws} (A = repair, B = held-out)} \\
124-A & 6{,}250 & 420 (12) & 21 (12) & 21 (12) \\
171-D & 7{,}776 & 1 (1)    & 6 (1)   & 1 (1) \\
194-A & 1{,}125 & 3 (2)    & 3 (2)   & 3 (2) \\
479-A & 64      & 8 (4)    & 4 (4)   & 4 (4) \\
\bottomrule
\end{tabular}
\end{table}

\begin{table}[p]
\caption{Choice of the budget factor $c$ in $Q=\lceil c\log_2|\Holes|\rceil$, replayed in plaintext with the same
learner. Each cell shows the number of runs solved within $Q$ and, after the slash, the number of these runs whose session
bound is also below $H_T$. We chose $c=2$, because this factor has the most pilot settings in which every run is solved
below $H_T$. The pilot runs use the synthetic sketches with seeds 0--2 and $N\in\{32,128\}$, while the evaluation uses seeds
3--7. The fresh runs use seeds 3--5, the runs on IntroClass and Codeflaws use seeds 0--2 in both directions, and the runs on
CodeContests use 62 tasks with seeds 0--4. Since the replay draws its own coins for the grader, its CodeContests counts at
$c=2$ differ slightly from Table~\ref{tab:summary} (217 and 266 instead of 217 and 264 solved runs).}
\label{tab:factor}
\centering\small\setlength{\tabcolsep}{5pt}
\begin{tabular}{@{}llrrrrr@{}}
\toprule
Suites & Family & Runs & $c=1$ & $c=2$ & $c=4$ & $c=8$ \\
\midrule
Pilot synthetic & dyadic & 96 & 37\,/\,33 & 68\,/\,33 & 80\,/\,25 & 84\,/\,12 \\
 & box & 96 & 61\,/\,22 & 79\,/\,27 & 84\,/\,9 & 84\,/\,6 \\
\addlinespace
Fresh synthetic & dyadic & 96 & 35\,/\,32 & 67\,/\,33 & 80\,/\,25 & 84\,/\,12 \\
 & box & 96 & 60\,/\,21 & 79\,/\,26 & 84\,/\,9 & 84\,/\,6 \\
\addlinespace
IntroClass & dyadic & 18 & 16\,/\,0 & 18\,/\,0 & 18\,/\,0 & 18\,/\,0 \\
 & box & 18 & 15\,/\,0 & 18\,/\,0 & 18\,/\,0 & 18\,/\,0 \\
\addlinespace
Codeflaws & dyadic & 30 & 26\,/\,8 & 30\,/\,9 & 30\,/\,9 & 30\,/\,0 \\
 & box & 30 & 30\,/\,9 & 30\,/\,9 & 30\,/\,3 & 30\,/\,0 \\
\addlinespace
CodeContests & dyadic & 310 & 130\,/\,121 & 217\,/\,173 & 259\,/\,135 & 294\,/\,80 \\
 & box & 310 & 195\,/\,152 & 266\,/\,165 & 298\,/\,110 & 305\,/\,60 \\
\bottomrule
\end{tabular}
\end{table}

\begin{table}[p]
\caption{Leakage of an honest grader on small sketches ($N=32$, uniform suites, $c=2$). The bounds are in bits, in the
tight form of Theorem~\ref{thm:leakage}. $\Phi$ is the width of $\Fam$. $\Phi_G$ is the largest number of boxes that
$\textsc{Grow}_{\Fam}$ can return for one candidate, over all inputs and labels (in brackets: reference labels only). The
oblivious search gives the same counts. For \texttt{sign}, we use the bound $|\{x\mid\pre(x)\}|(|\Outs|-1)$ on $\Phi_G$.
Cor.~\ref{cor:honest} gives the bound with $\Phi_G$ for every learner. The next two columns are for a learner that proposes
uniformly among the remaining candidates (three seeds). Here, \emph{tree} counts the answers that $\textsc{Grow}_{\Fam}$ can
return, which is an upper bound over all suites and all coins of the grader, and \emph{sampled} counts the distinct
transcripts of 50{,}000 suites, which is a lower bound for a grader with fixed coins. A dash means that we did not compute
the number, because the tree exceeds the node cap (3 million for \texttt{guard} and 400{,}000 for \texttt{sign}).
\emph{Grader} is $\log_2(|\Holes|+1)$.}
\label{tab:exact}
\centering\footnotesize\setlength{\tabcolsep}{2pt}
\begin{tabular}{@{}llrrrrrrrrr@{}}
\toprule
& & & & & & \multicolumn{2}{c}{every learner} & \multicolumn{2}{c}{uniform learner} & \\
\cmidrule(lr){7-8}\cmidrule(lr){9-10}
Sketch & Family & $|\Holes|$ & $Q$ & $\Phi$ & $\Phi_G$ & Thm.~\ref{thm:leakage} & Cor.~\ref{cor:honest} & Tree & Sampled & Grader \\
\midrule
\texttt{guard} & dyadic & 81 & 13 & 25 & 17 (12) & 60.5 & 53.3 (46.8) & 22.8--24.0 & 9.0--9.5 & 6.4 \\
 & box & 81 & 13 & 625 & 53 (28) & 120.7 & 74.5 (62.6) & 19.0--20.8 & 8.8--10.0 & 6.4 \\
\texttt{sign} & dyadic & 7{,}225 & 26 & 576 & $\le$804 & 238.4 & 238.4 & -- & 7.2--7.6 & 12.8 \\
 & box & 7{,}225 & 26 & $2^{19.0}$ & $\le$804 & 494.5 & 250.9 & -- & 7.4--8.3 & 12.8 \\
\bottomrule
\end{tabular}
\end{table}

\end{document}